\documentclass[a4paper,10pt,twoside]{article}

\usepackage{amssymb}
\usepackage{amsmath}
\usepackage{amsthm}
\usepackage{eqparbox}
\usepackage{leftindex}
\usepackage{wasysym}
\usepackage{float}
\usepackage{graphicx}
\usepackage[dvipsnames]{xcolor}
\usepackage{tikz}
\usetikzlibrary{arrows,shapes}
\usepackage{longtable}
\usepackage{natbib}

\tikzset{
  n/.style={draw, circle, minimum size=0.5em, inner sep=0pt, fill=blue!40!black}}
\newcolumntype{C}{>{$}c<{$}} 

\allowdisplaybreaks

\newtheorem{definition}{Definition}
\newtheorem{theorem}{Theorem}
\newtheorem{lemma}{Lemma}

\newtheorem{conjecture}{Conjecture}

\newcommand{\di}{\displaystyle}
\newcommand{\la}{\lambda}
\newcommand{\dint}{\mathop{\mathrm{d}}\nolimits\hskip-1pt}
\newcommand{\Ga}{\Gamma}
\newcommand{\N}{\mathbb{N}}
\newcommand{\R}{\mathbb{R}}
\newcommand{\Rp}{\R^{+}}
\newcommand{\Rpn}{\R^{+}_{0}}
\newcommand{\C}{\mathbb{C}}
\newcommand{\Hq}{\mathbb{H}}
\newcommand{\K}{\mathbb{K}}
\newcommand{\comp}{\mathrm{c}}
\newcommand{\E}{\mathop{\mathrm{E}}\nolimits}
\newcommand{\B}{\mathop{\mathrm{B}}\nolimits}
\newcommand{\e}{\mathop{\mathrm{e}}\nolimits}
\newcommand{\MR}[1]{\mathcal{M}^{\R}_{#1}}
\newcommand{\MK}[1]{\mathcal{M}^{\K}_{#1}}
\newcommand{\MC}[1]{\mathcal{M}^{\C}_{#1}}
\newcommand{\MQ}[1]{\mathcal{M}^{\Hq}_{#1}}
\newcommand{\NR}[1]{\mathcal{N}^{\R}_{#1}}

\newcommand{\NK}[1]{\mathcal{N}^{\mb{K}}_{#1}}
\newcommand{\Tr}{\mathop{\mathrm{Tr}}\nolimits}
\newcommand{\Diag}{\mathop{\mathrm{Diag}}\nolimits}

\newcommand{\gz}[1]{\left( #1\right)}
\newcommand{\sz}[1]{\left\lbrack #1\right\rbrack}
\newcommand{\kz}[1]{\left\lbrace #1\right\rbrace}
\newcommand{\scal}[1]{\left\langle #1\right\rangle}
\newcommand{\abs}[1]{\left\vert #1\right\vert}
\newcommand{\norm}[1]{\left\Vert #1\right\Vert}
\newcommand{\btop}[2]{\genfrac{}{}{0pt}{2}{#1}{#2}}
\newcommand{\HS}{\textrm{HS}}
\newcommand*{\Lm}[1]{L_{#1}}
\newcommand*{\Rm}[1]{R_{#1}}

\newcommand{\setvert}[1]{\left\vert\, #1 \right.}
\newcommand*{\mb}[1]{\mathbb{#1}}
\newcommand*{\mc}[1]{\mathcal{#1}}
\newcommand*{\mf}[1]{\mathfrak{#1}}

\newcommand{\tikzframe}[1]{
\vcenter{\hbox{
\begin{tikzpicture}[scale=0.2]
#1
\end{tikzpicture}}}}

\newcommand{\twonodes}{
\node (1) at (20bp,0bp) [n] {};
\node (2) at (120bp, 0bp) [n] {};}

\newcommand{\threenodestriangle}{
\node (1) at (20bp,0bp) [n] {};
\node (2) at (120bp,0bp) [n] {};
\node (3) at (70bp,87bp) [n] {};}

\newcommand{\threenodesline}{
\node (1) at (20bp,0bp) [n] {};
\node (2) at (120bp,0bp) [n] {};
\node (3) at (220bp,0bp) [n] {};
}

\newcommand{\fournodessquare}{
\node (1) at (20bp,0bp) [n] {};
\node (2) at (120bp,0bp) [n] {};
\node (3) at (20bp,100bp) [n] {};
\node (4) at (120bp,100bp) [n] {};
}

\newcommand{\fivenodespentagon}{
\node (1) at (20bp,0bp) [n] {};
\node (2) at (120bp,0bp) [n] {};
\node (3) at (151bp, 95bp) [n] {};
\node (4) at (70bp, 154bp) [n] {};
\node (5) at (-11bp, 95bp) [n] {};
}

\newcommand{\sixnodespentagonwithcenter}{
\node (1) at (20bp, 0bp) [n] {};
\node (2) at (120bp, 0bp) [n] {};
\node (3) at (151bp, 95bp) [n] {};
\node (4) at (70bp, 154bp) [n] {};
\node (5) at (-11bp, 95bp) [n] {};
\node (6) at (70bp, 77bp) [n] {};
}

\newcommand{\sixnodeshexagon}{
\node (1) at (20bp,0bp) [n] {};
\node (2) at (120bp,0bp) [n] {};
\node (3) at (170bp, 87bp) [n] {};
\node (4) at (120bp, 173bp) [n] {};
\node (5) at (20bp, 173bp) [n] {};
\node (6) at (-30.00bp, 87bp) [n] {};
}

\newcommand{\matelem}{\cdot}

\newcommand{\pentagoncenter}{\tikzframe{
\sixnodespentagonwithcenter
\draw [line width=2pt,draw=green] (1)--(2);
\draw [line width=2pt,draw=green] (2)--(3);
\draw [line width=2pt,draw=green] (3)--(4);
\draw [line width=2pt,draw=green] (4)--(5);
\draw [line width=2pt,draw=green] (5)--(1);
}}

\newcommand{\pentagoni}{\tikzframe{
\sixnodespentagonwithcenter
\draw [line width=2pt,draw=green] (1)--(2);
\draw [line width=2pt,draw=green] (2)--(3);
\draw [line width=2pt,draw=green] (3)--(4);
\draw [line width=2pt,draw=green] (4)--(5);
\draw [line width=2pt,draw=green] (5)--(1);
\draw [line width=2pt,draw=green] (4)--(6);
}}

\newcommand{\pentagonii}{\tikzframe{
\sixnodespentagonwithcenter
\draw [line width=2pt,draw=green] (1)--(2);
\draw [line width=2pt,draw=green] (2)--(3);
\draw [line width=2pt,draw=green] (3)--(4);
\draw [line width=2pt,draw=green] (4)--(5);
\draw [line width=2pt,draw=green] (5)--(1);
\draw [line width=2pt,draw=green] (1)--(6);
\draw [line width=2pt,draw=green] (2)--(6);
}}

\newcommand{\pentagonini}{\tikzframe{
\sixnodespentagonwithcenter
\draw [line width=2pt,draw=green] (1)--(2);
\draw [line width=2pt,draw=green] (2)--(3);
\draw [line width=2pt,draw=green] (3)--(4);
\draw [line width=2pt,draw=green] (4)--(5);
\draw [line width=2pt,draw=green] (5)--(1);
\draw [line width=2pt,draw=green] (1)--(6);
\draw [line width=2pt,draw=green] (3)--(6);
}}

\newcommand{\pentagoniii}{\tikzframe{
\sixnodespentagonwithcenter
\draw [line width=2pt,draw=green] (1)--(2);
\draw [line width=2pt,draw=green] (2)--(3);
\draw [line width=2pt,draw=green] (3)--(4);
\draw [line width=2pt,draw=green] (4)--(5);
\draw [line width=2pt,draw=green] (5)--(1);
\draw [line width=2pt,draw=green] (1)--(6);
\draw [line width=2pt,draw=green] (2)--(6);
\draw [line width=2pt,draw=green] (3)--(6);
}}

\newcommand{\pentagoniini}{\tikzframe{
\sixnodespentagonwithcenter
\draw [line width=2pt,draw=green] (1)--(2);
\draw [line width=2pt,draw=green] (2)--(3);
\draw [line width=2pt,draw=green] (3)--(4);
\draw [line width=2pt,draw=green] (4)--(5);
\draw [line width=2pt,draw=green] (5)--(1);
\draw [line width=2pt,draw=green] (1)--(6);
\draw [line width=2pt,draw=green] (2)--(6);
\draw [line width=2pt,draw=green] (4)--(6);
}}

\newcommand{\pentagoniiii}{\tikzframe{
\sixnodespentagonwithcenter
\draw [line width=2pt,draw=green] (1)--(2);
\draw [line width=2pt,draw=green] (2)--(3);
\draw [line width=2pt,draw=green] (3)--(4);
\draw [line width=2pt,draw=green] (4)--(5);
\draw [line width=2pt,draw=green] (5)--(1);
\draw [line width=2pt,draw=green] (1)--(6);
\draw [line width=2pt,draw=green] (2)--(6);
\draw [line width=2pt,draw=green] (3)--(6);
\draw [line width=2pt,draw=green] (4)--(6);
}}

\newcommand{\pentagoniiiii}{\tikzframe{
\sixnodespentagonwithcenter
\draw [line width=2pt,draw=green] (1)--(2);
\draw [line width=2pt,draw=green] (2)--(3);
\draw [line width=2pt,draw=green] (3)--(4);
\draw [line width=2pt,draw=green] (4)--(5);
\draw [line width=2pt,draw=green] (5)--(1);
\draw [line width=2pt,draw=green] (1)--(6);
\draw [line width=2pt,draw=green] (2)--(6);
\draw [line width=2pt,draw=green] (3)--(6);
\draw [line width=2pt,draw=green] (4)--(6);
\draw [line width=2pt,draw=green] (5)--(6);
}}

\newcommand{\reghexagon}{\tikzframe{
\sixnodeshexagon
\draw [line width=2pt,draw=green] (1)--(2);
\draw [line width=2pt,draw=green] (2)--(3);
\draw [line width=2pt,draw=green] (3)--(4);
\draw [line width=2pt,draw=green] (4)--(5);
\draw [line width=2pt,draw=green] (5)--(6);
\draw [line width=2pt,draw=green] (6)--(1);
}}

\newcommand{\hexagonduobletriangle}{\tikzframe{
\sixnodeshexagon
\draw [line width=2pt,draw=green] (1)--(2);
\draw [line width=2pt,draw=green] (2)--(3);
\draw [line width=2pt,draw=green] (3)--(4);
\draw [line width=2pt,draw=green] (4)--(5);
\draw [line width=2pt,draw=green] (5)--(6);
\draw [line width=2pt,draw=green] (6)--(1);
\draw [line width=2pt,draw=green] (2)--(4);
\draw [line width=2pt,draw=green] (5)--(1);
}}

\newcommand{\AMiiEiM}{
\gz{\begin{smallmatrix}
1&\matelem \\  &1\\
\end{smallmatrix}}}
\newcommand{\AMiiEiG}{\tikzframe{
\twonodes
}}
\newcommand{\AMiiEiCnV}{\pi}
\newcommand{\AMiiEiCdf}{\frac{1}{6}}
\newcommand{\AMiiEiCnVpBall}{1}
\newcommand{\AMiiEiRnV}{2}
\newcommand{\AMiiEiRdf}{\frac{\pi}{8}}
\newcommand{\AMiiEiRnVpBall}{1}

\newcommand{\AMiiEiiM}{
\gz{\begin{smallmatrix}
1&0\\ &1\\
\end{smallmatrix}}}
\newcommand{\AMiiEiiG}{\tikzframe{
\twonodes
\draw [line width=2pt,draw=green] (1)--(2);
}}
\newcommand{\AMiiEiiCnV}{1}
\newcommand{\AMiiEiiCdf}{1}
\newcommand{\AMiiEiiCnVpBall}{1}
\newcommand{\AMiiEiiRnV}{1}
\newcommand{\AMiiEiiRdf}{1}
\newcommand{\AMiiEiiRnVpBall}{1}

\newcommand{\AMiiiEiM}{
\gz{\begin{smallmatrix}
1&\matelem&\matelem\\  &1&\matelem\\ &  &1\\
\end{smallmatrix}}}
\newcommand{\AMiiiEiG}{\tikzframe{
\threenodestriangle
}}
\newcommand{\AMiiiEiCnV}{\frac{\pi^{3}}{4}}
\newcommand{\AMiiiEiCdf}{\frac{1}{7!}}
\newcommand{\AMiiiEiCnVpBall}{\frac{3}{2}}
\newcommand{\AMiiiEiRnV}{\frac{\pi^{2}}{2}}
\newcommand{\AMiiiEiRdf}{\frac{1}{5!}}
\newcommand{\AMiiiEiRnVpBall}{\frac{3\pi}{8}}

\newcommand{\AMiiiEiiM}{
\gz{\begin{smallmatrix}
1&0&\matelem\\  &1&\matelem\\ &  &1\\
\end{smallmatrix}}}
\newcommand{\AMiiiEiiG}{\tikzframe{
\threenodestriangle
\draw [line width=2pt,draw=green] (1)--(2);
}}
\newcommand{\AMiiiEiiCnV}{\frac{\pi^{2}}{2}}
\newcommand{\AMiiiEiiCdf}{\frac{2}{6!}}
\newcommand{\AMiiiEiiCnVpBall}{1}
\newcommand{\AMiiiEiiRnV}{\pi}
\newcommand{\AMiiiEiiRdf}{\frac{\pi}{96}}
\newcommand{\AMiiiEiiRnVpBall}{1}

\newcommand{\AMiiiEiiiM}{
\gz{\begin{smallmatrix}
1&0&\matelem\\  &1&0\\ &  &1\\
\end{smallmatrix}}}
\newcommand{\AMiiiEiiiG}{\tikzframe{
\threenodesline
\draw [line width=2pt,draw=green] (1) --(2);
\draw [line width=2pt,draw=green] (2) --(3);
}}
\newcommand{\AMiiiEiiiCnV}{\pi}
\newcommand{\AMiiiEiiiCdf}{\frac{1}{24}}
\newcommand{\AMiiiEiiiCnVpBall}{1}
\newcommand{\AMiiiEiiiRnV}{2}
\newcommand{\AMiiiEiiiRdf}{\frac{\pi}{24}}
\newcommand{\AMiiiEiiiRnVpBall}{1}

\newcommand{\AMiiiEivM}{
\gz{\begin{smallmatrix}
1&0&0\\  &1&0\\ &  &1\\
\end{smallmatrix}}}
\newcommand{\AMiiiEivG}{\tikzframe{
\threenodestriangle
\draw [line width=2pt,draw=green] (1) --(2);
\draw [line width=2pt,draw=green] (2) -- (3);
\draw [line width=2pt,draw=green] (3) -- (1);
}}
\newcommand{\AMiiiEivCnV}{1}
\newcommand{\AMiiiEivCdf}{\frac{1}{2}}
\newcommand{\AMiiiEivCnVpBall}{1}
\newcommand{\AMiiiEivRnV}{1}
\newcommand{\AMiiiEivRdf}{\frac{1}{2}}
\newcommand{\AMiiiEivRnVpBall}{1}

\newcommand{\AMivEiM}{
\gz{\begin{smallmatrix}
1&\matelem&\matelem&\matelem\\ &1&\matelem&\matelem\\ & &1&\matelem\\ & & &1\\
\end{smallmatrix}}}
\newcommand{\AMivEiG}{\tikzframe{
\fournodessquare
}}
\newcommand{\AMivEiCnV}{\frac{\pi^{6}}{108}}
\newcommand{\AMivEiCdf}{\frac{1295}{15!}}
\newcommand{\AMivEiCnVpBall}{\frac{20}{3}}
\newcommand{\AMivEiRnV}{\frac{32\pi^{2}}{27}}
\newcommand{\AMivEiRdf}{\frac{9\pi^{2}}{256\times 8!}}
\newcommand{\AMivEiRnVpBall}{\frac{64}{9\pi}}

\newcommand{\AMivEiiM}{
\gz{\begin{smallmatrix}
1&0&\matelem&\matelem\\ &1&\matelem&\matelem\\ & &1&\matelem\\ & & &1\\
\end{smallmatrix}}}
\newcommand{\AMivEiiG}{\tikzframe{
\fournodessquare
\draw [line width=2pt,draw=green] (1) -- (2);
}}
\newcommand{\AMivEiiCnV}{\frac{\pi^{5}}{36}}
\newcommand{\AMivEiiCdf}{\frac{144}{13!}}
\newcommand{\AMivEiiCnVpBall}{\frac{10}{3} }
\newcommand{\AMivEiiRnV}{\frac{8\pi^{2}}{9}}
\newcommand{\AMivEiiRdf}{\frac{9\pi}{16\times 8!}}
\newcommand{\AMivEiiRnVpBall}{\frac{5}{3} }

\newcommand{\AMivEiiiM}{
\gz{\begin{smallmatrix}
1&0&\matelem&\matelem\\ &1&0&\matelem\\ & &1&\matelem\\ & & &1
\end{smallmatrix}}}
\newcommand{\AMivEiiiG}{\tikzframe{
\threenodesline
\node (4) at (120bp,100bp) [n] {};
\draw [line width=2pt,draw=green] (1) -- (2);
\draw [line width=2pt,draw=green] (2) -- (3);
}}
\newcommand{\AMivEiiiCnV}{\frac{\pi^{4}}{12}}
\newcommand{\AMivEiiiCdf}{\frac{24}{11!}}
\newcommand{\AMivEiiiCnVpBall}{2}
\newcommand{\AMivEiiiRnV}{\frac{2\pi^{2}}{3}}
\newcommand{\AMivEiiiRdf}{\frac{3\pi}{8!}}
\newcommand{\AMivEiiiRnVpBall}{\frac{4}{3}}

\newcommand{\AMivEivM}{
\gz{\begin{smallmatrix}
1&0&\matelem&\matelem\\ &1&\matelem&\matelem\\ & &1&0\\ & & &1
\end{smallmatrix}}}
\newcommand{\AMivEivG}{\tikzframe{
\fournodessquare
  \draw [line width=2pt,draw=green] (1) -- (2);
  \draw [line width=2pt,draw=green] (3) -- (4);
}}
\newcommand{\AMivEivCnV}{\frac{\pi^{4}}{12}}
\newcommand{\AMivEivCdf}{\frac{16}{11!}}
\newcommand{\AMivEivCnVpBall}{2}
\newcommand{\AMivEivRnV}{\frac{2\pi^{2}}{3}}
\newcommand{\AMivEivRdf}{\frac{1}{7!}}
\newcommand{\AMivEivRnVpBall}{\frac{4}{3}}

\newcommand{\AMivEvM}{
\gz{\begin{smallmatrix}
1&0&0&0\\ &1&\matelem&\matelem\\ & &1&\matelem\\ & & &1
\end{smallmatrix}}}
\newcommand{\AMivEvG}{\tikzframe{
\node (1) at (90.0bp,120bp) [n] {};
\node (2) at (190.0bp,120bp) [n] {};
\node (3) at (3.0bp,170bp) [n] {};
\node (4) at (3.0bp,70.0bp) [n] {};
\draw [line width=2pt,draw=green] (1) -- (2);
\draw [line width=2pt,draw=green] (1) -- (3);
\draw [line width=2pt,draw=green] (1) -- (4);
}}
\newcommand{\AMivEvCnV}{\frac{\pi^{3}}{4}}
\newcommand{\AMivEvCdf}{\frac{8}{9!}}
\newcommand{\AMivEvCnVpBall}{\frac{3}{2}}
\newcommand{\AMivEvRnV}{\frac{\pi^{2}}{2}}
\newcommand{\AMivEvRdf}{\frac{1}{6!}}
\newcommand{\AMivEvRnVpBall}{\frac{3\pi}{8}}

\newcommand{\AMivEviM}{
\gz{\begin{smallmatrix}
1&0&0&\matelem\\ &1&\matelem&0\\ & &1&\matelem\\ & & &1
\end{smallmatrix}}}
\newcommand{\AMivEviG}{\tikzframe{
\threenodesline
\node (4) at (320.0bp,0bp) [n] {};
\draw [line width=2pt,draw=green] (1) -- (2);
\draw [line width=2pt,draw=green] (2) -- (3);
\draw [line width=2pt,draw=green] (3) -- (4);
}}
\newcommand{\AMivEviCnV}{\frac{\pi^{3}}{4}}
\newcommand{\AMivEviCdf}{\frac{4}{9!}}
\newcommand{\AMivEviCnVpBall}{\frac{3}{2}}
\newcommand{\AMivEviRnV}{\frac{\pi^{2}}{2}}
\newcommand{\AMivEviRdf}{\frac{\pi}{4\times 6!}}
\newcommand{\AMivEviRnVpBall}{\frac{3\pi}{8}}

\newcommand{\AMivEviiM}{
\gz{\begin{smallmatrix}
1&0&0&\matelem\\ &1&0&\matelem\\ & &1&\matelem\\ & & &1
\end{smallmatrix}}}
\newcommand{\AMivEviiG}{\tikzframe{
\threenodestriangle
\node (4) at (220bp,0bp) [n] {};
\draw [line width=2pt,draw=green] (1) -- (2);
\draw [line width=2pt,draw=green] (2) -- (3);
\draw [line width=2pt,draw=green] (3) -- (1);
}}
\newcommand{\AMivEviiCnV}{\frac{\pi^{3}}{6}}
\newcommand{\AMivEviiCdf}{\frac{6}{9!}}
\newcommand{\AMivEviiCnVpBall}{1}
\newcommand{\AMivEviiRnV}{\frac{4\pi}{3}}
\newcommand{\AMivEviiRdf}{\frac{3\pi^{2}}{32\times 6!}}
\newcommand{\AMivEviiRnVpBall}{1}

\newcommand{\AMivEviiiM}{
\gz{\begin{smallmatrix}
1&\matelem&\matelem&0\\ &1&0&0\\ & &1&0\\ & & &1
\end{smallmatrix}}}
\newcommand{\AMivEviiiG}{\tikzframe{
\threenodestriangle
\node (4) at (220bp,0bp) [n] {};
\draw [line width=2pt,draw=green] (1) -- (2);
\draw [line width=2pt,draw=green] (2) -- (3);
\draw [line width=2pt,draw=green] (1) -- (3);
\draw [line width=2pt,draw=green] (2) -- (4);
}}
\newcommand{\AMivEviiiCnV}{\frac{\pi^{2}}{2}}
\newcommand{\AMivEviiiCdf}{\frac{2}{7!}}
\newcommand{\AMivEviiiCnVpBall}{1}
\newcommand{\AMivEviiiRnV}{\pi}
\newcommand{\AMivEviiiRdf}{\frac{\pi}{4\times 5!}}
\newcommand{\AMivEviiiRnVpBall}{1}

\newcommand{\AMivEixM}{
\gz{\begin{smallmatrix}
1&\matelem&0&0\\ &1&0&0\\ & &1&\matelem\\ & & &1
\end{smallmatrix}}}
\newcommand{\AMivEixG}{\tikzframe{
\fournodessquare
\draw [line width=2pt,draw=green] (1) -- (2);
\draw [line width=2pt,draw=green] (2) -- (4);
\draw [line width=2pt,draw=green] (4) -- (3);
\draw [line width=2pt,draw=green] (3) -- (1);
}}
\newcommand{\AMivEixCnV}{\pi^{2}}
\newcommand{\AMivEixCdf}{\frac{1}{7!}}
\newcommand{\AMivEixCnVpBall}{2}
\newcommand{\AMivEixRnV}{4}
\newcommand{\AMivEixRdf}{\frac{\pi^{2}}{16\times 5!}}
\newcommand{\AMivEixRnVpBall}{\frac{4}{\pi}}

\newcommand{\AMivExM}{
\gz{\begin{smallmatrix}
1&\matelem&0&0\\ &1&0&0\\ & &1&0\\ & & &1
\end{smallmatrix}}}
\newcommand{\AMivExG}{\tikzframe{
\fournodessquare
\draw [line width=2pt,draw=green] (1) -- (3);
\draw [line width=2pt,draw=green] (1) -- (4);
\draw [line width=2pt,draw=green] (3) -- (4);
\draw [line width=2pt,draw=green] (2) -- (3);
\draw [line width=2pt,draw=green] (2) -- (4);
}}
\newcommand{\AMivExCnV}{\pi}
\newcommand{\AMivExCdf}{\frac{1}{5!}}
\newcommand{\AMivExCnVpBall}{1}
\newcommand{\AMivExRnV}{2}
\newcommand{\AMivExRdf}{\frac{\pi}{96}}
\newcommand{\AMivExRnVpBall}{1}

\newcommand{\AMivExiM}{
\gz{\begin{smallmatrix}
1&0&0&0\\ &1&0&0\\ & &1&0\\ & & &1
\end{smallmatrix}}}
\newcommand{\AMivExiG}{\tikzframe{
\fournodessquare
\draw [line width=2pt,draw=green] (1) -- (2);
\draw [line width=2pt,draw=green] (1) -- (3);
\draw [line width=2pt,draw=green] (1) -- (4);
\draw [line width=2pt,draw=green] (2) -- (3);
\draw [line width=2pt,draw=green] (2) -- (4);
\draw [line width=2pt,draw=green] (3) -- (4);
}}
\newcommand{\AMivExiCnV}{1}
\newcommand{\AMivExiCdf}{\frac{1}{6}}
\newcommand{\AMivExiCnVpBall}{1}
\newcommand{\AMivExiRnV}{1}
\newcommand{\AMivExiRdf}{\frac{1}{6}}
\newcommand{\AMivExiRnVpBall}{1}

\newcommand{\AMvEiM}{
\gz{\begin{smallmatrix}
1&\matelem&\matelem&\matelem&\matelem\\ &1&\matelem&\matelem&\matelem\\
 & &1&\matelem&\matelem\\ & & &1&\matelem\\ & & & &1\\
\end{smallmatrix}}}
\newcommand{\AMvEiG}{\tikzframe{
\fivenodespentagon
}}
\newcommand{\AMvEiCnV}{\frac{\pi^{10}}{27648}}
\newcommand{\AMvEiCdf}{\frac{2^{12}\times 3^{4}}{23!}}
\newcommand{\AMvEiCnVpBall}{\frac{525}{4}}
\newcommand{\AMvEiRnV}{\frac{3\pi^{6}}{128}}
\newcommand{\AMvEiRdf}{\frac{32}{14!}}
\newcommand{\AMvEiRnVpBall}{\frac{45\pi}{16}}

\newcommand{\AMvEiiM}{
\gz{\begin{smallmatrix}
1&0&\matelem&\matelem&\matelem\\ &1&\matelem&\matelem&\matelem\\ 
 & &1&\matelem&\matelem\\ & & &1&\matelem\\ & & & &1\\
\end{smallmatrix}}}
\newcommand{\AMvEiiG}{\tikzframe{
\fivenodespentagon
\draw [line width=2pt,draw=green] (1) -- (2);
}}
\newcommand{\AMvEiiCnV}{\frac{\pi^{9}}{6912}}
\newcommand{\AMvEiiCdf}{\frac{2^{11}\times 3^{5}}{22!}}
\newcommand{\AMvEiiCnVpBall}{\frac{105}{2}}
\newcommand{\AMvEiiRnV}{\frac{\pi^{5}}{16}}
\newcommand{\AMvEiiRdf}{\frac{9\pi}{2\times 13!}}
\newcommand{\AMvEiiRnVpBall}{\frac{945\pi}{512}}

\newcommand{\AMvEiiiM}{
\gz{\begin{smallmatrix}
1&0&\matelem&\matelem&\matelem\\ &1&0&\matelem&\matelem\\ 
 & &1&\matelem&\matelem\\ & & &1&\matelem\\ & & & &1\\
\end{smallmatrix}}}
\newcommand{\AMvEiiiG}{\tikzframe{
\fivenodespentagon
\draw [line width=2pt,draw=green] (5) -- (1);
\draw [line width=2pt,draw=green] (1) -- (2);
}}
\newcommand{\AMvEiiiCnV}{\frac{\pi^{8}}{1728}}
\newcommand{\AMvEiiiCdf}{\frac{2^{9}\times 3^{4}}{20!}}
\newcommand{\AMvEiiiCnVpBall}{\frac{70}{3}}
\newcommand{\AMvEiiiRnV}{\frac{\pi^{4}}{6}}
\newcommand{\AMvEiiiRdf}{\frac{9\pi}{4\times 12!}}
\newcommand{\AMvEiiiRnVpBall}{4}

\newcommand{\AMvEivM}{
\gz{\begin{smallmatrix}
1&0&\matelem&\matelem&\matelem\\ &1&\matelem&\matelem&\matelem\\ 
 & &1&0&\matelem\\ & & &1&\matelem\\ & & & &1\\
\end{smallmatrix}}}
\newcommand{\AMvEivG}{\tikzframe{
\fivenodespentagon
\draw [line width=2pt,draw=green] (1) -- (2);
\draw [line width=2pt,draw=green] (3) -- (4);
 
}}
\newcommand{\AMvEivCnV}{\frac{\pi^{8}}{1728}}
\newcommand{\AMvEivCdf}{\frac{2^{7}\times 3^{5}}{20!}}
\newcommand{\AMvEivCnVpBall}{\frac{70}{3}}
\newcommand{\AMvEivRnV}{\frac{\pi^{4}}{6}}
\newcommand{\AMvEivRdf}{\frac{81\pi^{2}}{128\times 12!}}
\newcommand{\AMvEivRnVpBall}{4}

\newcommand{\AMvEvM}{
\gz{\begin{smallmatrix}
1&0&0&0&\matelem\\ &1&\matelem&\matelem&\matelem\\ & &1&\matelem&\matelem\\ 
 & & &1&\matelem\\ & & & &1\\
\end{smallmatrix}}}
\newcommand{\AMvEvG}{\tikzframe{
\fivenodespentagon
\draw [line width=2pt,draw=green] (1) -- (2);
\draw [line width=2pt,draw=green] (1) -- (3);
\draw [line width=2pt,draw=green] (1) -- (4);
}}
\newcommand{\AMvEvCnV}{\frac{\pi^{7}}{432}}
\newcommand{\AMvEvCdf}{\frac{288}{17!}}
\newcommand{\AMvEvCnVpBall}{\frac{35}{3}}
\newcommand{\AMvEvRnV}{\frac{4\pi^{3}}{9}}
\newcommand{\AMvEvRdf}{\frac{27\pi^{2}}{64\times 11!}}
\newcommand{\AMvEvRnVpBall}{\frac{35}{12}}

\newcommand{\AMvEviM}{
\gz{\begin{smallmatrix}
1&0&0&\matelem&\matelem\\ &1&\matelem&0&\matelem\\ 
 & &1&\matelem&\matelem\\ & & &1&\matelem\\ & & & &1\\
\end{smallmatrix}}}
\newcommand{\AMvEviG}{\tikzframe{
\fivenodespentagon
\draw [line width=2pt,draw=green] (5) -- (1);
\draw [line width=2pt,draw=green] (1) -- (2);
\draw [line width=2pt,draw=green] (2) -- (3);
}}
\newcommand{\AMvEviCnV}{\frac{\pi^{7}}{432}}
\newcommand{\AMvEviCdf}{\frac{192}{17!}}
\newcommand{\AMvEviCnVpBall}{\frac{35}{3}}
\newcommand{\AMvEviRnV}{\frac{4\pi^{3}}{9}}
\newcommand{\AMvEviRdf}{\frac{9\pi}{8\times 11!}}
\newcommand{\AMvEviRnVpBall}{\frac{35}{12}}

\newcommand{\AMvEviiM}{
\gz{\begin{smallmatrix}
1&0&0&\matelem&\matelem\\ &1&\matelem&\matelem&\matelem\\ 
 & &1&\matelem&\matelem\\ & & &1&0\\ & & & &1\\
\end{smallmatrix}}}
\newcommand{\AMvEviiG}{\tikzframe{
\fivenodespentagon
\draw [line width=2pt,draw=green] (1) -- (2);
\draw [line width=2pt,draw=green] (3) -- (4);
\draw [line width=2pt,draw=green] (4) -- (5);
}}
\newcommand{\AMvEviiCnV}{\frac{\pi^{7}}{432}}
\newcommand{\AMvEviiCdf}{\frac{144}{17!}}
\newcommand{\AMvEviiCnVpBall}{\frac{35}{3}}
\newcommand{\AMvEviiRnV}{\frac{4\pi^{3}}{9}}
\newcommand{\AMvEviiRdf}{\frac{81\pi^{2}}{256\times 11!}}
\newcommand{\AMvEviiRnVpBall}{\frac{35}{12}}

\newcommand{\AMvEviiiM}{
\gz{\begin{smallmatrix}
1&0&0&\matelem&\matelem\\ &1&0&\matelem&\matelem\\ 
 & &1&\matelem&\matelem\\ & & &1&\matelem\\ & & & &1\\
\end{smallmatrix}}}
\newcommand{\AMvEviiiG}{\tikzframe{
\fivenodespentagon
\draw [line width=2pt,draw=green] (3) -- (4);
\draw [line width=2pt,draw=green] (4) -- (5);
\draw [line width=2pt,draw=green] (3) -- (5);
}}
\newcommand{\AMvEviiiCnV}{\frac{\pi^{7}}{576}}
\newcommand{\AMvEviiiCdf}{\frac{256}{17! }}
\newcommand{\AMvEviiiCnVpBall}{\frac{35}{4}}
\newcommand{\AMvEviiiRnV}{\frac{\pi^{4}}{8}}
\newcommand{\AMvEviiiRdf}{\frac{4}{11!}}
\newcommand{\AMvEviiiRnVpBall}{\frac{105\pi}{128}}

\newcommand{\AMvEixM}{
\gz{\begin{smallmatrix}
1&0&0&0&0\\ &1&\matelem&\matelem&\matelem\\ & &1&\matelem&\matelem\\ 
 & & &1&\matelem\\ & & & &1\\
\end{smallmatrix}}}
\newcommand{\AMvEixG}{\tikzframe{
\fivenodespentagon
\draw [line width=2pt,draw=green] (4) -- (5);
\draw [line width=2pt,draw=green] (4) -- (1);
\draw [line width=2pt,draw=green] (4) -- (2);
\draw [line width=2pt,draw=green] (4) -- (3);
}}
\newcommand{\AMvEixCnV}{\frac{\pi^{6}}{108}}
\newcommand{\AMvEixCdf}{\frac{81}{15!}}
\newcommand{\AMvEixCnVpBall}{\frac{20}{3}}
\newcommand{\AMvEixRnV}{\frac{32\pi^{2}}{27}}
\newcommand{\AMvEixRdf}{\frac{81\pi^{2}}{256\times 10!}}
\newcommand{\AMvEixRnVpBall}{\frac{64}{9\pi}}

\newcommand{\AMvExM}{
\gz{\begin{smallmatrix}
1&0&0&0&\matelem\\ &1&\matelem&\matelem&0\\ & &1&\matelem&\matelem\\ 
 & & &1&\matelem\\ & & & &1\\
\end{smallmatrix}}}
\newcommand{\AMvExG}{\tikzframe{
\fivenodespentagon
\draw [line width=2pt,draw=green] (5) -- (1);
\draw [line width=2pt,draw=green] (1) -- (2);
\draw [line width=2pt,draw=green] (2) -- (3);
\draw [line width=2pt,draw=green] (4) -- (1);
}}
\newcommand{\AMvExCnV}{\frac{\pi^{6}}{108}}
\newcommand{\AMvExCdf}{\frac{27}{15!}}
\newcommand{\AMvExCnVpBall}{\frac{20}{3}}
\newcommand{\AMvExRnV}{\frac{32\pi^{2}}{27}}
\newcommand{\AMvExRdf}{\frac{27\pi^{2}}{128\times 10!}}
\newcommand{\AMvExRnVpBall}{\frac{64}{9\pi}}

\newcommand{\AMvExiM}{
\gz{\begin{smallmatrix}
1&0&0&\matelem&\matelem\\ &1&\matelem&0&\matelem\\ & &1&\matelem&0\\ 
 & & &1&\matelem\\ & & & &1\\
\end{smallmatrix}}}
\newcommand{\AMvExiG}{\tikzframe{
\fivenodespentagon
\draw [line width=2pt,draw=green] (2) -- (3);
\draw [line width=2pt,draw=green] (3) -- (4);
\draw [line width=2pt,draw=green] (4) -- (5);
\draw [line width=2pt,draw=green] (5) -- (1);
}}
\newcommand{\AMvExiCnV}{\frac{\pi^{6}}{108}}
\newcommand{\AMvExiCdf}{\frac{18}{15!}}
\newcommand{\AMvExiCnVpBall}{\frac{20}{3}}
\newcommand{\AMvExiRnV}{\frac{32\pi^{2}}{27}}
\newcommand{\AMvExiRdf}{\frac{9\pi}{16\times 10!}}
\newcommand{\AMvExiRnVpBall}{\frac{64}{9\pi}}

\newcommand{\AMvExiiM}{
\gz{\begin{smallmatrix}
1&0&0&0&\matelem\\ &1&0&\matelem&\matelem\\ & &1&\matelem&\matelem\\ 
 & & &1&\matelem\\ & & & &1\\
\end{smallmatrix}}}
\newcommand{\AMvExiiG}{\tikzframe{
\fivenodespentagon
\draw [line width=2pt,draw=green] (3) -- (4);
\draw [line width=2pt,draw=green] (4) -- (5);
\draw [line width=2pt,draw=green] (3) -- (5);
\draw [line width=2pt,draw=green] (5) -- (1);
}}
\newcommand{\AMvExiiCnV}{\frac{\pi^{6}}{144}}
\newcommand{\AMvExiiCdf}{\frac{36}{15!}}
\newcommand{\AMvExiiCnVpBall}{5}
\newcommand{\AMvExiiRnV}{\frac{\pi^{3}}{3}}
\newcommand{\AMvExiiRdf}{\frac{3\pi}{4\times 10!}}
\newcommand{\AMvExiiRnVpBall}{2}

\newcommand{\AMvExiiiM}{
\gz{\begin{smallmatrix}
1&0&0&\matelem&\matelem\\ &1&0&\matelem&\matelem\\ & &1&\matelem&\matelem\\ 
 & & &1&0\\ & & & &1\\
\end{smallmatrix}}}
\newcommand{\AMvExiiiG}{\tikzframe{
\fivenodespentagon
\draw [line width=2pt,draw=green] (3) -- (4);
\draw [line width=2pt,draw=green] (4) -- (5);
\draw [line width=2pt,draw=green] (3) -- (5);
\draw [line width=2pt,draw=green] (1) -- (2);
}}
\newcommand{\AMvExiiiCnV}{\frac{\pi^{6}}{144}}
\newcommand{\AMvExiiiCdf}{\frac{18}{15!}}
\newcommand{\AMvExiiiCnVpBall}{5}
\newcommand{\AMvExiiiRnV}{\frac{\pi^{3}}{3}}
\newcommand{\AMvExiiiRdf}{\frac{9\pi}{16\times 10!}}
\newcommand{\AMvExiiiRnVpBall}{2}

\newcommand{\AMvExivM}{
\gz{\begin{smallmatrix}
1&\matelem&0&0&\matelem\\ &1&0&0&\matelem\\ & &1&0&\matelem\\ & & &1&\matelem\\ 
 & & & &1\\
\end{smallmatrix}}}
\newcommand{\AMvExivG}{\tikzframe{
\fivenodespentagon
\draw [line width=2pt,draw=green] (1) -- (2);
\draw [line width=2pt,draw=green] (2) -- (3);
\draw [line width=2pt,draw=green] (3) -- (5);
\draw [line width=2pt,draw=green] (5) -- (1);
}}
\newcommand{\AMvExivCnV}{\frac{\pi^{6}}{96}}
\newcommand{\AMvExivCdf}{\frac{24}{15!}}
\newcommand{\AMvExivCnVpBall}{\frac{15}{2}}
\newcommand{\AMvExivRnV}{\frac{\pi^{4}}{8}}
\newcommand{\AMvExivRdf}{\frac{2}{10!}}
\newcommand{\AMvExivRnVpBall}{\frac{3\pi}{4}}

\newcommand{\AMvExvM}{
\gz{\begin{smallmatrix}
1&0&0&0&0\\ &1&0&\matelem&\matelem\\ & &1&\matelem&\matelem\\ & & &1&\matelem\\ 
 & & & &1\\
\end{smallmatrix}}}
\newcommand{\AMvExvG}{\tikzframe{
\fivenodespentagon
\draw [line width=2pt,draw=green] (5) -- (2);
\draw [line width=2pt,draw=green] (5) -- (1);
\draw [line width=2pt,draw=green] (1) -- (2);
\draw [line width=2pt,draw=green] (2) -- (3);
\draw [line width=2pt,draw=green] (2) -- (4);
}}
\newcommand{\AMvExvCnV}{\frac{\pi^{5}}{36}}
\newcommand{\AMvExvCdf}{\frac{144}{14!}}
\newcommand{\AMvExvCnVpBall}{\frac{10}{3}}
\newcommand{\AMvExvRnV}{\frac{8\pi^{2}}{9}}
\newcommand{\AMvExvRdf}{\frac{9\pi}{16\times 9!}}
\newcommand{\AMvExvRnVpBall}{\frac{5}{3}}

\newcommand{\AMvExviM}{
\gz{\begin{smallmatrix}
1&0&0&0&\matelem\\ &1&0&\matelem&0\\ & &1&\matelem&\matelem\\ & & &1&\matelem\\ 
 & & & &1\\
\end{smallmatrix}}}
\newcommand{\AMvExviG}{\tikzframe{
\fivenodespentagon
\draw [line width=2pt,draw=green] (3) -- (4);
\draw [line width=2pt,draw=green] (4) -- (5);
\draw [line width=2pt,draw=green] (3) -- (5);
\draw [line width=2pt,draw=green] (5) -- (1);
\draw [line width=2pt,draw=green] (3) -- (2);
}}
\newcommand{\AMvExviCnV}{\frac{\pi^{5}}{36}}
\newcommand{\AMvExviCdf}{\frac{72}{14!}}
\newcommand{\AMvExviCnVpBall}{\frac{10}{3}}
\newcommand{\AMvExviRnV}{\frac{8\pi^{2}}{9}}
\newcommand{\AMvExviRdf}{\frac{9\pi^{2}}{64\times 9!}}
\newcommand{\AMvExviRnVpBall}{\frac{5}{3}}

\newcommand{\AMvExviiM}{
\gz{\begin{smallmatrix}
1&0&0&0&\matelem\\ &1&0&\matelem&\matelem\\ & &1&\matelem&\matelem\\ & & &1&0\\ 
 & & & &1\\
\end{smallmatrix}}}
\newcommand{\AMvExviiG}{\tikzframe{
\fivenodespentagon
\draw [line width=2pt,draw=green] (3) -- (4);
\draw [line width=2pt,draw=green] (4) -- (5);
\draw [line width=2pt,draw=green] (3) -- (5);
\draw [line width=2pt,draw=green] (5) -- (1);
\draw [line width=2pt,draw=green] (1) -- (2);
}}
\newcommand{\AMvExviiCnV}{\frac{\pi^{5}}{36}}
\newcommand{\AMvExviiCdf}{\frac{48}{14!}}
\newcommand{\AMvExviiCnVpBall}{\frac{10}{3}}
\newcommand{\AMvExviiRnV}{\frac{8\pi^{2}}{9}}
\newcommand{\AMvExviiRdf}{\frac{3\pi}{8\times 9!}}
\newcommand{\AMvExviiRnVpBall}{\frac{5}{3}}

\newcommand{\AMvExviiiM}{
\gz{\begin{smallmatrix}
1&0&0&0&\matelem\\ &1&0&0&\matelem\\ & &1&\matelem&\matelem\\ & & &1&\matelem\\ 
 & & & &1\\
\end{smallmatrix}}}
\newcommand{\AMvExviiiG}{\tikzframe{
\fivenodespentagon
\draw [line width=2pt,draw=green] (5) -- (2);
\draw [line width=2pt,draw=green] (5) -- (1);
\draw [line width=2pt,draw=green] (1) -- (2);
\draw [line width=2pt,draw=green] (2) -- (3);
\draw [line width=2pt,draw=green] (3) -- (5);
}}
\newcommand{\AMvExviiiCnV}{\frac{\pi^{5}}{48}}
\newcommand{\AMvExviiiCdf}{\frac{96}{14!}}
\newcommand{\AMvExviiiCnVpBall}{\frac{5}{2}}
\newcommand{\AMvExviiiRnV}{\frac{\pi^{3}}{4}}
\newcommand{\AMvExviiiRdf}{\frac{\pi}{2\times 9!}}
\newcommand{\AMvExviiiRnVpBall}{\frac{15\pi}{32}}

\newcommand{\AMvExixM}{
\gz{\begin{smallmatrix}
1&\matelem&0&\matelem&0\\ &1&0&\matelem&0\\ & &1&0&\matelem\\ & & &1&\matelem\\ 
 & & & &1\\
\end{smallmatrix}}}
\newcommand{\AMvExixG}{\tikzframe{
\fivenodespentagon
\draw [line width=2pt,draw=green] (5) -- (1);
\draw [line width=2pt,draw=green] (1) -- (2);
\draw [line width=2pt,draw=green] (2) -- (3);
\draw [line width=2pt,draw=green] (3) -- (5);
\draw [line width=2pt,draw=green] (4) -- (5);
}}
\newcommand{\AMvExixCnV}{\frac{\pi^{5}}{24}}
\newcommand{\AMvExixCdf}{\frac{48}{14!}}
\newcommand{\AMvExixCnVpBall}{5}
\newcommand{\AMvExixRnV}{\frac{\pi^{3}}{3}}
\newcommand{\AMvExixRdf}{\frac{3\pi}{8\times 9!}}
\newcommand{\AMvExixRnVpBall}{\frac{5\pi}{8}}

\newcommand{\AMvExxM}{
\gz{\begin{smallmatrix}
1&0&0&\matelem&\matelem\\ &1&\matelem&0&\matelem\\ & &1&\matelem&0\\ & & &1&0\\ 
 & & & &1\\
\end{smallmatrix}}}
\newcommand{\AMvExxG}{\tikzframe{
\fivenodespentagon
\draw [line width=2pt,draw=green] (1) -- (2);
\draw [line width=2pt,draw=green] (2) -- (3);
\draw [line width=2pt,draw=green] (3) -- (4);
\draw [line width=2pt,draw=green] (4) -- (5);
\draw [line width=2pt,draw=green] (5) -- (1);
}}
\newcommand{\AMvExxCnV}{\scriptscriptstyle\frac{\pi^{7}-9\pi^{5}}{24}}
\newcommand{\AMvExxCdf}{\frac{32}{14!}}
\newcommand{\AMvExxCnVpBall}{\scriptscriptstyle 5\pi^{2}-45}
\newcommand{\AMvExxRnV}{\pi^{2}}
\newcommand{\AMvExxRdf}{\frac{1}{9!}}
\newcommand{\AMvExxRnVpBall}{\frac{15}{8}}

\newcommand{\AMvExxiM}{
\gz{\begin{smallmatrix}
1&\matelem&\matelem&0&0\\ &1&\matelem&0&0\\ & &1&\matelem&0\\ & & &1&0\\ & & & &1\\
\end{smallmatrix}}}
\newcommand{\AMvExxiG}{\tikzframe{
\fivenodespentagon
\draw [line width=2pt,draw=green] (1) -- (5);
\draw [line width=2pt,draw=green] (1) -- (4);
\draw [line width=2pt,draw=green] (2) -- (5);
\draw [line width=2pt,draw=green] (2) -- (4);
\draw [line width=2pt,draw=green] (3) -- (4);
\draw [line width=2pt,draw=green] (5) -- (4);
}}
\newcommand{\AMvExxiCnV}{\frac{\pi^{4}}{12}}
\newcommand{\AMvExxiCdf}{\frac{2}{11!}}
\newcommand{\AMvExxiCnVpBall}{2}
\newcommand{\AMvExxiRnV}{\frac{2\pi^{2}}{3}}
\newcommand{\AMvExxiRdf}{\frac{3\pi}{8\times 8!}}
\newcommand{\AMvExxiRnVpBall}{\frac{4}{3}}

\newcommand{\AMvExxiiM}{
\gz{\begin{smallmatrix}
1&0&\matelem&0&0\\ &1&\matelem&0&0\\ & &1&\matelem&0\\ & & &1&\matelem\\ & & & &1\\
\end{smallmatrix}}}
\newcommand{\AMvExxiiG}{\tikzframe{
\fivenodespentagon
\draw [line width=2pt,draw=green] (5) -- (1);
\draw [line width=2pt,draw=green] (1) -- (2);
\draw [line width=2pt,draw=green] (2) -- (3);
\draw [line width=2pt,draw=green] (3) -- (5);
\draw [line width=2pt,draw=green] (5) -- (2);
\draw [line width=2pt,draw=green] (3) -- (4);
}}
\newcommand{\AMvExxiiCnV}{\frac{\pi^{4}}{12}}
\newcommand{\AMvExxiiCdf}{\frac{1}{11!}}
\newcommand{\AMvExxiiCnVpBall}{2}
\newcommand{\AMvExxiiRnV}{\frac{2\pi^{2}}{3}}
\newcommand{\AMvExxiiRdf}{\frac{3\pi^{2}}{32\times 8!}}
\newcommand{\AMvExxiiRnVpBall}{\frac{4}{3}}

\newcommand{\AMvExxiiiM}{
\gz{\begin{smallmatrix}
1&\matelem&\matelem&0&0\\ &1&0&\matelem&0\\ & &1&\matelem&0\\ & & &1&0\\ & & & &1\\
\end{smallmatrix}}}
\newcommand{\AMvExxiiiG}{\tikzframe{
\fivenodespentagon
\draw [line width=2pt,draw=green] (4) -- (5);
\draw [line width=2pt,draw=green] (5) -- (1);
\draw [line width=2pt,draw=green] (4) -- (1);
\draw [line width=2pt,draw=green] (4) -- (3);
\draw [line width=2pt,draw=green] (4) -- (2);
\draw [line width=2pt,draw=green] (2) -- (3);
}}
\newcommand{\AMvExxiiiCnV}{\frac{\pi^{4}}{12}}
\newcommand{\AMvExxiiiCdf}{\frac{16}{12!}}
\newcommand{\AMvExxiiiCnVpBall}{2}
\newcommand{\AMvExxiiiRnV}{\frac{2\pi^{2}}{3}}
\newcommand{\AMvExxiiiRdf}{\frac{1}{8!}}
\newcommand{\AMvExxiiiRnVpBall}{\frac{4}{3}}

\newcommand{\AMvExxivM}{
\gz{\begin{smallmatrix}
1&\matelem&\matelem&0&0\\ &1&0&0&0\\ & &1&\matelem&0\\ & & &1&\matelem\\ & & & &1\\
\end{smallmatrix}}}
\newcommand{\AMvExxivG}{\tikzframe{
\fivenodespentagon
\draw [line width=2pt,draw=green] (1) -- (4);
\draw [line width=2pt,draw=green] (1) -- (5);
\draw [line width=2pt,draw=green] (2) -- (3);
\draw [line width=2pt,draw=green] (2) -- (4);
\draw [line width=2pt,draw=green] (2) -- (5);
\draw [line width=2pt,draw=green] (3) -- (5);
}}
\newcommand{\AMvExxivCnV}{\frac{\pi^{4}}{8}}
\newcommand{\AMvExxivCdf}{\frac{8}{12!}}
\newcommand{\AMvExxivCnVpBall}{3}
\newcommand{\AMvExxivRnV}{\frac{\pi^{3}}{4}}
\newcommand{\AMvExxivRdf}{\frac{\pi}{4\times 8!}}
\newcommand{\AMvExxivRnVpBall}{\frac{\pi}{2}}

\newcommand{\AMvExxvM}{
\gz{\begin{smallmatrix}
1&\matelem&\matelem&0&0\\ &1&\matelem&0&0\\ & &1&0&0\\ & & &1&\matelem\\ & & & &1\\
\end{smallmatrix}}}
\newcommand{\AMvExxvG}{\tikzframe{
\fivenodespentagon
\draw [line width=2pt,draw=green] (3) -- (1);
\draw [line width=2pt,draw=green] (4) -- (1);
\draw [line width=2pt,draw=green] (5) -- (1);
\draw [line width=2pt,draw=green] (3) -- (2);
\draw [line width=2pt,draw=green] (4) -- (2);
\draw [line width=2pt,draw=green] (5) -- (2);
}}
\newcommand{\AMvExxvCnV}{\frac{\pi^{4}}{4}}
\newcommand{\AMvExxvCdf}{\frac{8}{12!}}
\newcommand{\AMvExxvCnVpBall}{6}
\newcommand{\AMvExxvRnV}{\pi^{2}}
\newcommand{\AMvExxvRdf}{\frac{\pi}{4\times 8!}}
\newcommand{\AMvExxvRnVpBall}{2}

\newcommand{\AMvExxviM}{
\gz{\begin{smallmatrix}
1&0&0&0&\matelem\\ &1&0&0&\matelem\\ & &1&0&\matelem\\ & & &1&\matelem\\ & & & &1\\
\end{smallmatrix}}}
\newcommand{\AMvExxviG}{\tikzframe{
\fivenodespentagon
\draw [line width=2pt,draw=green] (1) -- (2);
\draw [line width=2pt,draw=green] (2) -- (3);
\draw [line width=2pt,draw=green] (3) -- (5);
\draw [line width=2pt,draw=green] (5) -- (1);
\draw [line width=2pt,draw=green] (1) -- (3);
\draw [line width=2pt,draw=green] (2) -- (5);
}}
\newcommand{\AMvExxviCnV}{\frac{\pi^{4}}{24}}
\newcommand{\AMvExxviCdf}{\frac{2}{11!}}
\newcommand{\AMvExxviCnVpBall}{1}
\newcommand{\AMvExxviRnV}{\frac{\pi^{2}}{2}}
\newcommand{\AMvExxviRdf}{\frac{\pi^{2}}{8\times 8!}}
\newcommand{\AMvExxviRnVpBall}{1}

\newcommand{\AMvExxviiM}{
\gz{\begin{smallmatrix}
1&\matelem&\matelem&0&0\\ &1&0&0&0\\ & &1&0&0\\ & & &1&\matelem\\ & & & &1\\
\end{smallmatrix}}}
\newcommand{\AMvExxviiG}{\tikzframe{
\fivenodespentagon
\draw [line width=2pt,draw=green] (1) -- (2);
\draw [line width=2pt,draw=green] (2) -- (3);
\draw [line width=2pt,draw=green] (3) -- (4);
\draw [line width=2pt,draw=green] (4) -- (5);
\draw [line width=2pt,draw=green] (5) -- (1);
\draw [line width=2pt,draw=green] (1) -- (3);
\draw [line width=2pt,draw=green] (2) -- (5);
}}
\newcommand{\AMvExxviiCnV}{\frac{\pi^{3}}{2}}
\newcommand{\AMvExxviiCdf}{\frac{2}{10!}}
\newcommand{\AMvExxviiCnVpBall}{3}
\newcommand{\AMvExxviiRnV}{2\pi}
\newcommand{\AMvExxviiRdf}{\frac{\pi^{2}}{16\times 7!}}
\newcommand{\AMvExxviiRnVpBall}{\frac{3}{2}}

\newcommand{\AMvExxviiiM}{
\gz{\begin{smallmatrix}
1&\matelem&\matelem&0&0\\ &1&\matelem&0&0\\ & &1&0&0\\ & & &1&0\\ & & & &1\\
\end{smallmatrix}}}
\newcommand{\AMvExxviiiG}{\tikzframe{
\fivenodespentagon
\draw [line width=2pt,draw=green] (2) -- (3);
\draw [line width=2pt,draw=green] (3) -- (4);
\draw [line width=2pt,draw=green] (4) -- (5);
\draw [line width=2pt,draw=green] (5) -- (1);
\draw [line width=2pt,draw=green] (3) -- (5);
\draw [line width=2pt,draw=green] (1) -- (3);
\draw [line width=2pt,draw=green] (2) -- (5);
}}
\newcommand{\AMvExxviiiCnV}{\frac{\pi^{3}}{4}}
\newcommand{\AMvExxviiiCdf}{\frac{8}{10!}}
\newcommand{\AMvExxviiiCnVpBall}{\frac{3}{2}}
\newcommand{\AMvExxviiiRnV}{\frac{\pi^{2}}{2}}
\newcommand{\AMvExxviiiRdf}{\frac{1}{7!}}
\newcommand{\AMvExxviiiRnVpBall}{\frac{3\pi}{8}}

\newcommand{\AMvExxixM}{
\gz{\begin{smallmatrix}
1&\matelem&\matelem&0&0\\ &1&0&0&0\\ & &1&\matelem&0\\ & & &1&0\\ & & & &1\\
\end{smallmatrix}}}
\newcommand{\AMvExxixG}{\tikzframe{
\fivenodespentagon
\draw [line width=2pt,draw=green] (2) -- (3);
\draw [line width=2pt,draw=green] (3) -- (4);
\draw [line width=2pt,draw=green] (4) -- (5);
\draw [line width=2pt,draw=green] (5) -- (1);
\draw [line width=2pt,draw=green] (3) -- (5);
\draw [line width=2pt,draw=green] (1) -- (4);
\draw [line width=2pt,draw=green] (2) -- (4);
}}
\newcommand{\AMvExxixCnV}{\frac{\pi^{3}}{4}}
\newcommand{\AMvExxixCdf}{\frac{4}{10!}}
\newcommand{\AMvExxixCnVpBall}{\frac{3}{2}}
\newcommand{\AMvExxixRnV}{\frac{\pi^{2}}{2}}
\newcommand{\AMvExxixRdf}{\frac{\pi}{4\times 7!}}
\newcommand{\AMvExxixRnVpBall}{\frac{3\pi}{8}}

\newcommand{\AMvExxxM}{
\gz{\begin{smallmatrix}
1&0&0&0&0\\ &1&0&0&\matelem\\ & &1&0&\matelem\\ & & &1&\matelem\\ & & & &1\\
\end{smallmatrix}}}
\newcommand{\AMvExxxG}{\tikzframe{
\fivenodespentagon
\draw [line width=2pt,draw=green] (1) -- (2);
\draw [line width=2pt,draw=green] (2) -- (3);
\draw [line width=2pt,draw=green] (3) -- (5);
\draw [line width=2pt,draw=green] (5) -- (1);
\draw [line width=2pt,draw=green] (1) -- (3);
\draw [line width=2pt,draw=green] (5) -- (2);
\draw [line width=2pt,draw=green] (3) -- (4);
}}
\newcommand{\AMvExxxCnV}{\frac{\pi^{3}}{6}}
\newcommand{\AMvExxxCdf}{\frac{6}{10!}}
\newcommand{\AMvExxxCnVpBall}{1}
\newcommand{\AMvExxxRnV}{\frac{4\pi}{3}}
\newcommand{\AMvExxxRdf}{\frac{3\pi^{2}}{32\times 7!}}
\newcommand{\AMvExxxRnVpBall}{1}

\newcommand{\AMvExxxiM}{
\gz{\begin{smallmatrix}
1&\matelem&0&0&0\\ &1&0&0&0\\ & &1&\matelem&0\\ & & &1&0\\ & & & &1\\
\end{smallmatrix}}}
\newcommand{\AMvExxxiG}{\tikzframe{
\fivenodespentagon
\draw [line width=2pt,draw=green] (1) -- (3);
\draw [line width=2pt,draw=green] (1) -- (4);
\draw [line width=2pt,draw=green] (1) -- (5);
\draw [line width=2pt,draw=green] (2) -- (3);
\draw [line width=2pt,draw=green] (2) -- (4);
\draw [line width=2pt,draw=green] (2) -- (5);
\draw [line width=2pt,draw=green] (3) -- (5);
\draw [line width=2pt,draw=green] (4) -- (5);
}}
\newcommand{\AMvExxxiCnV}{\pi^{2}}
\newcommand{\AMvExxxiCdf}{\frac{1}{8!}}
\newcommand{\AMvExxxiCnVpBall}{2}
\newcommand{\AMvExxxiRnV}{4}
\newcommand{\AMvExxxiRdf}{\frac{\pi^{2}}{16\times 6!}}
\newcommand{\AMvExxxiRnVpBall}{\frac{4}{\pi}}

\newcommand{\AMvExxxiiM}{
\gz{\begin{smallmatrix}
1&\matelem&\matelem&0&0\\ &1&0&0&0\\ & &1&0&0\\ & & &1&0\\ & & & &1\\
\end{smallmatrix}}}
\newcommand{\AMvExxxiiG}{\tikzframe{
\fivenodespentagon
\draw [line width=2pt,draw=green] (1) -- (4);
\draw [line width=2pt,draw=green] (1) -- (5);
\draw [line width=2pt,draw=green] (2) -- (3);
\draw [line width=2pt,draw=green] (2) -- (4);
\draw [line width=2pt,draw=green] (2) -- (5);
\draw [line width=2pt,draw=green] (3) -- (4);
\draw [line width=2pt,draw=green] (3) -- (5);
\draw [line width=2pt,draw=green] (4) -- (5);
}}
\newcommand{\AMvExxxiiCnV}{\frac{\pi^{2}}{2}}
\newcommand{\AMvExxxiiCdf}{\frac{2}{8!}}
\newcommand{\AMvExxxiiCnVpBall}{1}
\newcommand{\AMvExxxiiRnV}{\pi}
\newcommand{\AMvExxxiiRdf}{\frac{\pi}{4\times 6!}}
\newcommand{\AMvExxxiiRnVpBall}{1}

\newcommand{\AMvExxxiiiM}{
\gz{\begin{smallmatrix}
1&\matelem&0&0&0\\ &1&0&0&0\\ & &1&0&0\\ & & &1&0\\ & & & &1\\
\end{smallmatrix}}}
\newcommand{\AMvExxxiiiG}{\tikzframe{
\fivenodespentagon
\draw [line width=2pt,draw=green] (1) -- (3);
\draw [line width=2pt,draw=green] (1) -- (4);
\draw [line width=2pt,draw=green] (1) -- (5);
\draw [line width=2pt,draw=green] (2) -- (3);
\draw [line width=2pt,draw=green] (2) -- (4);
\draw [line width=2pt,draw=green] (2) -- (5);
\draw [line width=2pt,draw=green] (3) -- (4);
\draw [line width=2pt,draw=green] (3) -- (5);
\draw [line width=2pt,draw=green] (4) -- (5);
}}
\newcommand{\AMvExxxiiiCnV}{\pi}
\newcommand{\AMvExxxiiiCdf}{\frac{1}{6!}}
\newcommand{\AMvExxxiiiCnVpBall}{1}
\newcommand{\AMvExxxiiiRnV}{2}
\newcommand{\AMvExxxiiiRdf}{\frac{\pi}{4\times 5!}}
\newcommand{\AMvExxxiiiRnVpBall}{1}

\newcommand{\AMvExxxivM}{
\gz{\begin{smallmatrix}
1&0&0&0&0\\ &1&0&0&0\\ & &1&0&0\\ & & &1&0\\ & & & &1\\
\end{smallmatrix}}}
\newcommand{\AMvExxxivG}{\tikzframe{
\fivenodespentagon
\draw [line width=2pt,draw=green] (1) -- (2);
\draw [line width=2pt,draw=green] (1) -- (3);
\draw [line width=2pt,draw=green] (1) -- (4);
\draw [line width=2pt,draw=green] (1) -- (5);
\draw [line width=2pt,draw=green] (2) -- (3);
\draw [line width=2pt,draw=green] (2) -- (4);
\draw [line width=2pt,draw=green] (2) -- (5);
\draw [line width=2pt,draw=green] (3) -- (4);
\draw [line width=2pt,draw=green] (3) -- (5);
\draw [line width=2pt,draw=green] (4) -- (5);
}}
\newcommand{\AMvExxxivCnV}{1}
\newcommand{\AMvExxxivCdf}{\frac{1}{24}}
\newcommand{\AMvExxxivCnVpBall}{1}
\newcommand{\AMvExxxivRnV}{1}
\newcommand{\AMvExxxivRdf}{\frac{1}{24}}
\newcommand{\AMvExxxivRnVpBall}{1}

\title{Volumes of Constrained Quantum State Spaces}
\author{P\'eter Strinyi\thanks{peter.strinyi@proton.me}, 
  Attila Andai\thanks{andatt@gmail.com}\\
  Department of Analysis and Operations Research,\\
  Institute of Mathematics,\\
  Budapest University of Technology and Economics,\\
  M\H{u}egyetem rkp. 3., H-1111 Budapest, Hungary}
\date{\today}

\begin{document}

\maketitle

\begin{abstract}
We study the Euclidean volume of those quantum state spaces, where a selected
  set of elements of the density matrices is fixed to be zero.
This type of constraint arises naturally from the notion of quantum coherence,
  state pinching, and quantum information theory.
Our approach is an extension of the method introduced by Andai, which 
  exploits an iterated fibre bundle structure of the quantum state space.
We introduce the notion of \emph{simply volume-computable} and 
  \emph{decomposition volume-computable} state spaces, whose volume can be evaluated
  using the presented method and theorems.
We show that the structure of the constraints can be naturally represented by graphs, 
  translating the volume-computability criteria and the corresponding decomposition 
  procedures into graph-theoretic terms. 
In particular, we formulate the volume-computability problem as a graph 
  reduction problem and use this framework to identify and compute the volumes of 
  various constrained state spaces.
As additional results, we obtain volume and integral formulas for the unit ball of 
  rectangular matrices equipped with the operator norm.
These results reveal connections between the geometry of constrained state spaces and
  graph theory.
\end{abstract}

\section*{Introduction}

The volume of the quantum mechanical state space with respect to the geometry 
  induced by the Hilbert--Schmidt inner product was previously determined by 
  \.{Z}yczkowski and Sommers \cite{ZyczkowskiSommers2003} and by Andai \cite{Andai2006}. 
These works provide important foundations for the geometric study 
  of quantum state spaces; see also \cite{BengtssonZyczkowski2017} for a comprehensive 
  account of the geometry of density matrices.
Even in a brief historical overview of this subject, Slater's pioneering results
  in state space volume computations \cite{Slater1999Hall,Slater1999Apriori} from 1999 
  deserve mention.
\medskip

In this work, we extend the method introduced by Andai to the case in which constraints 
  are imposed on the state space.
The constraints considered in this work require an arbitrary collection of 
  off-diagonal matrix elements to vanish. 
These constraints also have a natural physical interpretation from several perspectives. 
We illustrate these physical interpretations through several examples 
  arising in different contexts.
\smallskip

For example, such constraints are naturally related to the notion of quantum coherence,
  which has been extensively studied in the framework of quantum information theory 
  \cite{Streltsov2017}. 
\smallskip

In terms of expectation values of observables, the vanishing of an off-diagonal matrix
  element of a density matrix can be expressed as the simultaneous vanishing of the 
  expectation values of two suitable self-adjoint operators. 
These operators represent the two complementary components of coherence between the 
  corresponding basis states. 
Consequently, imposing selected zero-entry constraints amounts to restricting the state 
  space to density matrices satisfying prescribed expectation-value conditions. 
From this perspective, the volume computations developed here characterize the Euclidean 
  geometry of the family of quantum states compatible with a given collection of such 
  constraints. 
In particular, they quantify the geometric freedom that remains when selected coherences 
  are excluded.
\smallskip

An important special case of the constraints considered in this work is closely 
  related to the notion of pinching \cite{Hayashi2006,Tomamichel2016} 
  in quantum information theory. 
The fixed-point set of a pinching map associated with the spectral projections 
  of a given self-adjoint operator consists precisely of the density matrices that 
  commute with that operator.
Equivalently, these are the density matrices that are block diagonal with respect to the 
  corresponding spectral decomposition. 
Thus, volume computations for such constrained state spaces can also be viewed as 
  determining the Euclidean volume of families of pinched states. 
The zero-entry constraints considered in this work are, however, more general, 
  since arbitrary prescribed zero patterns need not arise from a pinching map.
\smallskip

Block-diagonal states arise naturally in another area of physics. 
Consider the set of density matrices commuting with a given self-adjoint operator. 
This set has a natural physical interpretation in terms of symmetries and dynamical 
  invariance. 
The relationship between quantum states and symmetries has been studied extensively 
  in quantum information theory, particularly in the context of quantum resource theories
  of asymmetry; see, for example,
  \cite{Gour2025,MarvianSpekkens2014b,MarvianSpekkens2014a}. 
When the operator is a Hamiltonian, the commuting density matrices are precisely the 
  stationary states of the corresponding closed quantum system. 
More generally, if the operator generates a one-parameter unitary symmetry, 
  the commuting density matrices are exactly the states invariant under that symmetry. 
The spectral decomposition of the operator induces a decomposition of the Hilbert space
  into mutually orthogonal sectors, and the commutation condition excludes coherences 
  between sectors associated with distinct eigenvalues, while allowing 
  arbitrary quantum coherence within degenerate eigenspaces. 
Consequently, the volume computed in this work characterizes the Euclidean geometry 
  of the family of quantum states compatible with a prescribed symmetry or dynamical 
  constraint. 
Its dependence on the eigenvalue multiplicities provides a geometric description of the 
  role played by degeneracies in determining the available quantum degrees of freedom.
\smallskip

Finally, we mention that recently, volume computations have also been considered 
  for particular classes of
  quantum states, including two-qubit states and structured families such as X-states 
  \cite{HuongKhoi2024,WangBernad2025}, which is a special case of our studied
  constrained state spaces.
\medskip

The main idea behind Andai's volume computation \cite{Andai2006} is the observation 
  that the state space has a special iterated fibre bundle structure. 
This method led to the first analytical results on the separability probability of 
  qubit-qubit systems \cite{LovasAndai2017} and was successfully applied 
  to determine the volumes of spaces of quantum channels 
  \cite{LovasAndai2016,LovasAndai2018}.

The constraints considered in this work, which require selected matrix elements 
  to vanish, fit naturally into this iterated bundle structure. 
However, evaluating the resulting volumes can lead to highly challenging integrals 
  in some cases.

In this paper, we introduce the notions of \emph{simply volume-computable} and 
  \emph{decomposition volume-computable} state spaces, for which the volume can be
  evaluated using the presented method. 
We also show that these computations can be naturally translated into the language 
  of graph theory, where the definitions and theorems introduced here lead to 
  well-known and natural graph-theoretic concepts. 
In particular, we show that the question of whether the volume of a constrained 
  state space can be computed, as well as the method used to evaluate 
  the corresponding integral, can be formulated as a graph reduction problem.
Among the intermediate results, it is worth mentioning that we have some
  interesting volume and integral formulas for the unit ball of $n\times m$ matrices 
  in the operator norm.
\medskip

The manuscript is self-contained, we present all the mathematical background to follow the calculations. 
The only general reference we use is Bhatia's book \cite{Bhatia1997} 
  for standard linear algebraic notation and terminology.
The paper is organized as follows.
\smallskip

In Section 1, we introduce the notation used throughout the paper and 
  recall some elementary integral formulas and linear algebraic lemmas 
  needed for the later computations. 
In the final subsection, we specify the measure used in our calculations. 
We also review the most relevant results previously obtained in this area, 
  to the best of our knowledge.

In Section 2, we present a method for computing the volumes of quantum state spaces
  subject to the earlier mentioned constraints.
In the first subsection, we illustrate the method in detail for the space 
  of $4\times 4$ density matrices subject to given constraints. 
In the second subsection, we derive volume and other integral formulas for state spaces 
  subject to more general, but still well-behaving constraints. 
Finally, in the last subsection, we introduce a simplification 
  that will be useful in the subsequent calculations.

In Section 3, we discuss the computational difficulties that arise when evaluating 
  the volumes of state spaces subject to general constraints.

In Section 4, we study block matrix decompositions. 
In the first subsection, we derive useful formulas for volumes and certain integrals 
  over the unit ball of operators. 
These results are used in the second subsection to determine the volumes of 
  state spaces constructed from smaller state spaces serving as building blocks. 
In the final subsection, we characterize the class of state spaces whose volume
  can be computed using the methods developed in this paper.
 
In Section 5, we introduce a useful graph representation of constrained state spaces. 
We begin by translating the main notation and theorems into graph-theoretic language. 
We then show how many different types of constrained state space volumes can be computed
  using the proposed method, considering density matrices up to $7\times 7$. 
Finally, we present an exceptional volume computation for a state space of $5\times 5$ 
  density matrices with a special constraint.

\section{Basic Lemmas and Notations}

We use the symbol $\K$ as a short-hand notation to substitute the letters 
  $\R$, $\C$ and $\Hq$ representing the real, complex and quaternionic fields. 
The real dimension of the field $\K$ is denoted by $d$, where $d=1,2$ and $4$ for 
  $\K=\R,\C$ and $\Hq$.
By $\K^{n\times m}$, we denote the space of $n\times m$ matrices with entries 
  taken from the field $\K$, and by $\K^{n}$, we denote the vector space formed by 
  $n$-long sequences of numbers from $\K$. 
For vectors $x\in\K^{n}$, we will use only the Euclidean norm, defined by
 $\di\norm{x} = \gz{\sum_{i = 1}^{n}\abs{x_{i}}^{2}}^{1/2}$.
On many occasions, we will denote the elements of a matrix using lower case letters. 
E.g.\@, for the element of a matrix $A$ that is in the $i^{\text{th}}$ row and 
  $j^{\text{th}}$ column, we will write $a_{ij}$. 
Additionally, for the diagonal elements of a matrix $A$, we will only use a single index. 
We also use the notation $\kz{1,2,\ldots n} \eqcolon \sz{n}$ for some $n\in\N$.

The quantum mechanical state space consists of real, complex or quaternionic 
  self-adjoint positive matrices with trace 1. 
A state $D$ is called a faithful state if the eigenvalues of $D$ are strictly positive, 
  or equivalently $D>0$.
We consider the faithful states only.
\begin{equation*}
\MK{n} \coloneq \kz{A\in\K^{n\times n} \setvert{A = A^{*}, 0<A, \Tr A = 1}}
\end{equation*}
The real dimensions of these state spaces are
\begin{equation*}
\dim\MR{n} = \frac{\gz{n + 2}\gz{n - 1}}{2},\quad
\dim\MC{n} = n^{2} - 1,\quad
\dim\MQ{n} = 2n^2 - n - 1.
\end{equation*}
These dimensions can be expressed as $\di\dim\MK{n}=\frac{(n-1)(nd+2)}{2}$.

\subsection{Auxiliary Integral Formulas}

Many of the later calculations depend on some identities related 
  to the gamma and beta functions.

\begin{definition}
Consider a function $\Ga:\Rp\to\R$ such that $\forall z\in\Rp$
\begin{equation*}
\Ga\gz{z} = \int_{0}^{\infty} t^{z - 1}\e^{-t}\dint t.
\end{equation*}
\end{definition}

\begin{definition}
We define the beta function $\B:\Rp\times\Rp\to\R$ such that, for all 
  $z_{1}, z_{2}\in\Rp$
\begin{equation*}
\B\gz{z_{1},z_{2}} = \int_{0}^{1} t^{z_{1}-1}\gz{1 - t}^{z_{2}-1}\dint t.
\end{equation*}
More generally, with $n$ variables, for all parameters 
  $z_{1}, z_{2},\ldots,z_{n}\in\Rpn$ 
\begin{equation*}
\B\gz{z_{1},z_{2},\ldots,z_{n}} = \hskip-5pt 
\int\limits_{\btop{t_{1}+t_{2}+\ldots+t_{n-1}\leq 1}{0\leq t_{1},t_{2},\ldots,t_{n-1}}} 
  \hskip-10pt \gz{\prod_{i=1}^{n-1}t_{i}^{z_{i}-1}}
  \gz{1 - \sum_{i=1}^{n-1}t_{i}}^{z_{n}-1}\hskip-5pt
\dint t_{1}\dint t_{2}\ldots\dint t_{n-1}.
\end{equation*}
\end{definition}

Note the relation between the above two functions
\begin{equation}
\label{eq:BetaIdentity}
\B\gz{z_{1}, z_{2}} 
  = \frac{\Ga\gz{z_{1}}\Ga\gz{z_{2}}}{\Ga\gz{z_{1} + z_{2}}}\qquad
\B\gz{z_{1}, z_{2},\ldots,z_{n}} 
  = \frac{\Ga\gz{z_{1}}\Ga\gz{z_{2}}\ldots\Ga\gz{z_{n}}}
         {\Ga\gz{z_{1} + z_{2}+\ldots+z_{n}}}
\end{equation}
holding true $\forall z_{1},z_{2},\ldots,z_{n}\in\Rp$.

It is well known, that the volume enclosed by an $n$-ball and its respective surface 
  can be expressed using the gamma function.

\begin{lemma}
The volume of the $n$-ball can be expressed in the form
\begin{equation*}
V\gz{n,r} = \frac{r^{n}\pi^{\frac{n}{2}}}{\Ga\gz{\frac{n}{2} + 1}}.
\end{equation*}
Moreover, the surface $F_{n-1}$ of a unit sphere in an $n$ dimensional space
  is simply the derivative of the volume with respect to $r$, thus
\begin{equation*}
F\gz{n-1,r} = \frac{\dint V\gz{n,r}}{\dint r}
=\frac{nr^{n-1}\pi^{\frac{n}{2}}}{\Ga\gz{\frac{n}{2} + 1}}.
\end{equation*}
\end{lemma}

We will mostly use the surface of the $n$-sphere of radius $1$. 
For this reason we introduce the notation
\begin{equation*}
F_{n-1}=\frac{n\pi^{\frac{n}{2}}}{\Ga\gz{\frac{n}{2}+1}}.
\end{equation*}

We also have to following identities.

\begin{lemma}\label{lemma_beta}
For some parameters $z_{1},z_{2}\in\Rp$ and $s\in\Rp$, the integral identities
\begin{align*}
&\int_{0}^{s}t^{z_{1}}\gz{s - t}^{z_{2}}\dint t 
= s^{1+z_{1}+z_{2}}\frac{\Ga\gz{z_{1}+1}\Ga\gz{z_{2} + 1}}{\Ga\gz{z_{1} + z_{2} + 2}},\\
&\int_{0}^{1}t^{z_{1}}\gz{1 - t^{2}}^{z_{2}}\dint t 
=\frac{\Ga\gz{\frac{z_{1} + 1}{2}}\Ga\gz{z_{2} + 1}}{2\Ga\gz{\frac{z_{1}+3}{2}+z_{2}}}
\end{align*}
hold.
\end{lemma}

\begin{proof}
The identities are direct consequences of the definition of the beta function 
  and its relation to the gamma function.
\end{proof}

A key step in deriving volume formulae for constrained quantum state spaces is the 
  integration over spherical domains, where the radial dependence of the integrand is 
  analogous to that appearing in Lemma~\ref{lemma_beta}.

To simplify the expressions that follow, we introduce the notation
\begin{equation*}
H_{z_{1},z_{2}}\coloneqq
F_{z_{1}-1}
\frac{\Gamma\gz{\frac{z_{1}}{2}}\Gamma(z_{2}+1)}
{2\Gamma\gz{\frac{z_{1}}{2}+z_{2}+1}},
\end{equation*}
  which separates the spherical and radial contributions. 
This expression can be written more compactly as
\begin{equation*}
H_{z_{1},z_{2}}=\frac{\pi^{\frac{z_{1}}{2}}\Gamma(z_{2}+1)}
{\Gamma\gz{\frac{z_{1}}{2}+z_{2}+1}}.
\end{equation*}

We are also going to use some integral formulas when integrating on some subset of the $n$-dimensional Euclidean space. The integration is always performed with respect to the Lebesgue measure, which will be denoted by $\la_{n}$.

\begin{lemma}\label{lemma_simplex}
Consider the unit simplex in the $n$-dimensional Euclidean space given by the set
\begin{equation*}
\Delta_{n - 1} \coloneq \kz{x = \gz{x_{1},x_{2},\ldots,x_{n}}\in\left]0,1\right[^{n} 
  \setvert{\sum_{i = 1}^{n}x_{i} = 1}}.
\end{equation*}
Then for some parameters $\alpha_{1},\alpha_{2},\dots,\alpha_{n}\in\Rp_{0}$, 
  the identity
\begin{equation*}
\int\limits_{\Delta_{n - 1}}\prod_{i = 1}^{n}x_{i}^{\alpha_{i}}\dint\la_{n - 1}\gz{x} 
= \frac{\di{\prod_{i = 1}^{n}\Ga\gz{\alpha_{i} + 1}}}
  {\Ga\gz{\di{\sum_{i = 1}^{n}\alpha_{i}} + n}}
\end{equation*}
holds.
\end{lemma}
\begin{proof}
This is just a reformulation of a well-known identity for the
  multivariate beta function, which was mentioned in Equation~\eqref{eq:BetaIdentity}.
\end{proof}

\begin{lemma}\label{lemma_norm}
Consider the set
\begin{equation*}
\B_{\K}\gz{n,\varrho} \coloneq \kz{x = \gz{x_{1},x_{2},\ldots,x_{n}}\in\K^{n} 
  \setvert{\norm{x} < \varrho}}.
\end{equation*}
Suppose that $f:\K^n\to\R$ is a continuous function that only depends on the norm of its 
  argument, that is there is a function $\widetilde{f}:\sz{0,\varrho}\to\R$ such that,
  $f\gz{x}=\widetilde{f}\gz{\norm{x}}$ for all $x\in\B_{\K}\gz{n,\varrho}$. 
Then the integral of $f$ on the ball of radius $\varrho$ can be expressed as
\begin{equation*}
\int\limits_{\B_{\K}\gz{n,\varrho}}f\gz{\norm{x}}\dint\la_{dn}\gz{x} 
= F_{dn - 1}\int_{0}^{\varrho}\widetilde{f}\gz{r}r^{dn - 1}\dint r,
\end{equation*}
where $d$ is the real dimension of the field $\K$.
\end{lemma}

\begin{proof}
This is an elementary proposition and can most easily be proven by switching 
  to generalized spherical coordinates $\gz{r = \norm{x}, \Omega}$.
\end{proof}

The next lemma provides one of our main tools, alongside the previously 
  introduced integral formula for the simplex.

\begin{lemma}\label{lemma_ellipse}
Assume that $T\in\K^{n\times n}$ is a self-adjoint positive definite matrix and
  $\varrho\in\Rp$ is a parameter. 
For some $n\in\N^{+}$, consider the set
\begin{equation*}
\E_{d\times n}^{\K}\gz{T,\varrho} 
\coloneq \kz{x\in\K^{n} \setvert{\scal{x,Tx} < \varrho}}.
\end{equation*}
Suppose that $m \in \Rp_{0}$ is a parameter. Then the integral identity
\begin{equation*}
\int\limits_{\E_{dn}^{\K}\gz{T,\varrho}}\gz{\varrho - \scal{x, Tx}}^{m}
  \dint \la_{d n}\gz{x} 
= \frac{\varrho^{\frac{dn}{2} + m}}{\gz{\det T}^{d/2}}H_{dn,m}
\end{equation*}
holds.
\end{lemma}

\begin{proof}
We only prove the statement for the real case, from which the other cases promptly follow.
Since the axes of the ellipsoid are not aligned with the canonical basis vectors in the 
  general setting, we must first perform a transformation into a new basis, where  
  parallelism to the axes is ensured. 
Trivially, this is an orthogonal transformation; hence the corresponding Jacobian is 
  simply $1$. 
We must also transform the ellipsoid into the unit sphere by diagonalizing 
  the matrix $T$, which introduces the Jacobian
\begin{equation*}
\prod_{i = 1}^{n}\sqrt{\frac{\varrho}{\Lambda_{i}}} = \frac{\varrho^{\frac{n}{2}}}{\sqrt{\det T}},
\end{equation*}
  where $\gz{\Lambda_{i}}_{i \in \sz{n}}$ are the eigenvalues of the matrix $T$. 
Using the previous Lemma~\ref{lemma_norm}, we get for the integral
\begin{equation*}
\frac{\varrho^{\frac{n}{2} + m}}{\sqrt{\det T}}F_{n - 1}
\int_{0}^{1}\gz{1 - r^2}^{m}r^{n-1}\dint r.
\end{equation*}
Considering the second identity of Lemma~\ref{lemma_beta} yields our original claim.
\end{proof}

We will also need an indicator function.

\begin{definition}
For a subset $X\in\N$, we denote its indicator function by $\chi_{X}$.
\begin{equation*}
\chi_{X}:\N \to \kz{0,1}, \quad \chi_{X}\gz{x} = 
\begin{cases}
1 & \text{if}\ x \in X,\\
0 & \text{if}\ x \notin X.
\end{cases}
\end{equation*}
\end{definition}

\subsection{Linear Algebraic Preliminaries}

In the sequel, we will often have to deal with sub-matrices. 
We denote the upper-left $k\times k$ sub-matrix of a matrix $A\in\K^{n\times n}$ 
  ($k \leq n$) by $A_{k}$. 
Analogously, for the lower-right $k\times k$ sub-matrix of the same matrix, 
  we will use the notation $A_{\Bar{k}}$. 
We are also going to need another matrix defined as 
  $T_{k} \coloneq \gz{\det A_{k}}\times\gz{A_{k}}^{-1}$. 
Trivially, the determinant of the matrix $T_{k}$ is $\gz{\det A_{k}}^{k - 1}$. 
We have the following elementary proposition from linear algebra.

\begin{lemma}\label{lemma_det_simple}
Consider a matrix $A\in\K^{n\times n}$ such that it is self-adjoint and positive definite. The determinant of this matrix can be expressed as
\begin{equation*}
\det A_{n} = a_{n}\det A_{n - 1} - \scal{x^{\gz{n}},T_{n - 1}x^{\gz{n}}},
\end{equation*}
  where the vector $x^{\gz{n}}=(a_{1n},a_{2n},\dots,a_{n-1,n})\in \K^{n - 1}$ 
  is the vector composed of the first $n - 1$ elements of the last column 
  of the matrix $A$.
\end{lemma}

\begin{proof}
The identity is just a direct consequence of the Laplace expansion of the determinant.
\end{proof}

We might make slight modifications to the previous claim if certain elements 
  of the matrix $A$ are set to zero by default. 
Before continuing, we introduce some notation.

\begin{definition}
Let $X\subseteq\sz{n}$ be a finite set endowed with the usual ordering, and let
  $\varphi_X:\sz{|X|}\to X$ be the unique order-preserving bijection. 
For $A\in\K^{n\times n}$, we denote by $A^{(X)}$ the submatrix obtained 
  by selecting the rows and columns indexed by $X$, with entries
$(A^{(X)})_{ij}=a_{\varphi_{X}(i),\varphi_{X}(j)}$ for all $i,j\in\sz{|X|}$.

Similarly, for $k\in\sz{n}$ we denote by $x^{(k,X)}$ the subvector obtained 
  by selecting the entries indexed by $X$ from the $k$-th column of $A$, i.e.,
  $x^{(k,X)}_i=a_{\varphi_X(i),k}$ for all $i\in\sz{|X|}$.
\end{definition}

We will use this notation to formulate modifications of Lemma~\ref{lemma_det_simple}.

\begin{lemma}\label{lemma_det_zeros}
Consider some index set $I\subseteq\sz{n - 1}$ along with its complement 
  $I^{\comp}$, that is $I^{\comp}\coloneq \sz{n-1}\setminus I$. 
Suppose that the matrix $A\in\MK{n}$ is such that $\forall i\in I: a_{ni} = a_{in} = 0$. 
Consider the matrix 
  $\gz{T_{n-1}}^{\gz{I^{\comp}}}\in\K^{\abs{I^{\comp}}\times\abs{I^{\comp}}}$ 
  and the vector $x^{\gz{n,I^{\comp}}}\in\K^{\abs{I^{\comp}}}$. 
Then, the identity
\begin{equation*}
\det A_{n} = a_{n}\det A_{n - 1} 
  - \scal{x^{\gz{n,I^{\comp}}},\gz{T_{n - 1}}^{\gz{I^{\comp}}}x^{\gz{n,I^{\comp}}}}
\end{equation*}
holds. Furthermore, we also have that
\begin{equation*}
\det \gz{T_{n - 1}}^{\gz{I^{\comp}}} = \det A^{\gz{I}}\times
  \gz{\det A_{n - 1}}^{n - \abs{I} - 2}.
\end{equation*}
\end{lemma}

\subsection{Riemannian Volume Element and Earlier Results}

We compute volumes with respect to the Euclidean metric induced by the Hilbert--Schmidt
  inner product $\scal{A,B}=\Tr(AB)$ on the space of self-adjoint matrices. 
We parametrize the $n\times n$ self-adjoint trace-one matrices 
  with the first $n-1$ diagonal entries as
  independent variables, expressing the last one through the trace constraint.
Each independent off-diagonal entry from the field $\K$ is paremeterized by $d$ real 
  variables.
The Hilbert--Schmidt metric is induced by $\dint s^{2}=\Tr\gz{\dint A^{2}}$, 
  since $A$ is self-adjoint and trace one, we have
\begin{equation*}
\dint s^{2}=\sum_{i=1}^{n-1}\dint A_{ii}^{2}+\gz{\sum_{i=1}^{n-1}\dint A_{ii}}^{2} 
  +2\sum_{1\leq i<j\leq n}\abs{\dint A_{ij}}^{2}.
\end{equation*}
The induced metric separates into orthogonal diagonal and off-diagonal contributions. 
From the above expression we have that each independent off-diagonal real entry
  contributes by a $\sqrt{2}$ factor to the Riemannian volume density.
Now focus on only the diagonal entries.
The metric matrix of the diagonal entries is
\begin{equation}
g_{ij}=1+\delta_{ij},\quad i,j=1,2,\dots,n-1;
\end{equation}
  whose determinant is $n$. 
Hence, the diagonal coordinates contribute a factor $\sqrt{n}$ to the 
  Riemannian volume density.

In summary, if $S$ denotes the set of independent off-diagonal entries 
  in the state space over $\K$, the resulting volume element is
\begin{equation*}
dV=\sqrt{2}^{\abs{S}d}\sqrt{n}\times\gz{\prod_{i=1}^{n-1}da_i}\times
  \gz{\prod_{(i,j)\in S}da_{ij}}.
\end{equation*}

When integrating over different constrained matrix spaces, we compute the integral 
  of the constant function $1$ with respect to the measure
\begin{equation*}
\gz{\prod_{i=1}^{n-1}da_i}\times \gz{\prod_{(i,j)\in S}da_{ij}}.
\end{equation*}
The result will be called to volume.
Multiplying it by the factor
\begin{equation}
\label{eq:HSfactor}
\alpha_{S,d,n}\coloneq \sqrt{2}^{\abs{S}d}\sqrt{n},
\end{equation}
  yields the corresponding volume with respect to the Hilbert--Schmidt metric, 
  which we will refer to as the Hilbert--Schmidt volume, 
  to distinguish it from the previously defined volume.

Finally we present the previous results from \cite{Andai2006} in a compact form.

\begin{theorem}
\label{theor_previousdetintegral}
Consider the state space $\MK{n}$ and the function ${\det}^{\alpha}$ for some parameter
  $\alpha\in\Rpn$.
Then we have
\begin{align}
\int\limits_{\MK{n}}{\det}^{\alpha}\dint\la_{\mc{D}_{n}^{\K}}
  &=\frac{\pi^{\frac{dn(n-1)}{4}} \Gamma\gz{\frac{d(n-1)}{2}+\alpha+1}}
        {\Gamma\gz{\frac{dn(n-1)}{2}+\alpha n+n}}\times
  \prod_{i=0}^{n-2}\Gamma\gz{\frac{di}{2}+\alpha+1}\\
&\eqcolon W(\MK{n},{\det}^{\alpha}),
\end{align}
  where $\mc{D}_{n}^{\K}\coloneq\dim\MK{n}$.
\end{theorem}

For $\alpha=0$ we have the volume of the state space 
  $W(\MK{n},1)=V\gz{\MK{n}}$ 
  and the expected value of the $\det^{\alpha}$ function can be computed as
\begin{equation}
\mb{E}_{n}^{\K}\gz{{\det}^{\alpha}}
  =\frac{W(\MK{n},{\det}^{\alpha})}{W(\MK{n},1)}.
\end{equation}

\section{Volume of the State Space with Respect to the 
  Lebesgue Measure - Some Results Concerning Simple Cases}
\subsection{A Simple Example}\label{subs:example}

Before deriving general volume formulas for quantum state spaces with prescribed 
  zero off-diagonal entries, we first consider a simple example to explain 
  the basic idea of our method.

To that end, let us define as an example constrained state space $\MR{4,\text{ex}}$ be the space composed of $4\times 4$ real states of the form 
\begin{equation}
\label{eq:examplestatespace}
A=\begin{pmatrix}
a&x&y&0\\
x&b&0&0\\
y&0&c&z\\
0&0&z&d
\end{pmatrix}.
\end{equation}
 
For the above matrix to be an element of $\MR{4,\text{ex}}$, we must ensure that 
  it is positive definite; that is, all of its leading principal minors 
  should be positive (i.e., $\det A_{i} > 0$ for all $i\in\sz{4}$), 
  and its trace is equal to $1$. 
Using Lemma~\ref{lemma_det_zeros} the positivity condition can be formulated as
\begin{equation*}
\forall i\in\sz{4}:\quad a_{i}\det A_{i - 1} > \scal{x^{\gz{i,I_{i}^{\comp}}},
  \gz{T_{i - 1}}^{\gz{I_{i}^{\comp}}}x^{\gz{i,I_{i}^{\comp}}}},
\end{equation*}
  for appropriate index sets $I_{i}$ and the trace condition is
$\gz{a,b,c,d}\in\Delta_{3}$.

Now, we simply have to integrate with respect to all non-zero elements 
  while abiding by these constraints. 
To do so, we keep the diagonal and $A_{3}$ fixed, and we integrate with respect 
  to the last column. 

Using Lemma~\ref{lemma_det_zeros} with index set $I_{4}=\kz{1,2}$, 
  the $\det A_{4}>0$ inequality can be written as
\begin{equation*}
d\det A_{3}>\scal{z,\gz{T_{3}}^{\gz{\kz{3}}}z},
\end{equation*}
where $\gz{T_{3}}^{\gz{\kz{3}}}$ is just a number
\begin{equation*}
\gz{T_{3}}^{\gz{\kz{3}}}=\det A_{2}.
\end{equation*}
Using Lemma~\ref{lemma_det_zeros}
Integrating with respect the last column is
\begin{equation*}
V(A_{3})=
\int\limits_{\E_{1}^{\R}\gz{\det A_{2}, d\det A_{3}}}
  \hskip-25pt  \dint z 
= \frac{\gz{d\det A_{3}}^{1/2}}{\gz{\det A_{2}}^{1/2}}H_{1,0}.
\end{equation*}
Where in the first equality, we used Lemma~\ref{lemma_ellipse}, and in the second, 
  we invoked the second part of Lemma~\ref{lemma_det_zeros}. 
As one might already suspect, we continue by keeping $A_{2}$ and the diagonal fixed, 
  and we integrate with respect to the next column.

The $\det A_{3}>0$ inequality can be written as
\begin{equation*}
c\det A_{2}>\scal{y,\gz{T_{2}}^{\gz{\kz{1}}}y},
\end{equation*}
where $\gz{T_{2}}^{\gz{\kz{1}}}=b$.
For fixed $A_{2}$ and diagonal components, the volume is
\begin{align*}
V(A_{2})&=d^{1/2}H_{1,0}\gz{\det A_{2}}^{-1/2}
\hskip-15pt \int\limits_{\E_{1}^{\R}\gz{b, c\det A_{2}}}
\hskip-15pt\gz{\det A_{3}}^{1/2}\dint y \\
&=d^{1/2}H_{1,0}\gz{\det A_{2}}^{-1/2}
\hskip-15pt \int\limits_{\E_{1}^{\R}\gz{b, c\det A_{2}}}
\hskip-15pt\gz{c\det A_{2}- by^{2} }^{1/2} \dint y \\
& = d^{1/2}H_{1,0}\gz{\det A_{2}}^{-1/2}\times c\gz{\det A_{2}} b^{-1/2} H_{1,1/2}\\
& = d^{1/2}cb^{-1/2}\gz{\det A_{2}}^{1/2}H_{1,0}H_{1,1/2}.
\end{align*}

Moving onto the last column (while still keeping the diagonal fixed, of course) 
  yields
\begin{align*}
V(a,b,c,d)&=d^{1/2}cb^{-1/2}H_{1,0}H_{1,1/2}
  \hskip-5pt\int\limits_{\E_{1}^{R}\gz{1, ab }}
\hskip-5pt\gz{\det A_{2}}^{1/2}\dint x\\
&=d^{1/2}cb^{-1/2}H_{1,0}H_{1,1/2}\times ab H_{1,1/2}
=ab^{1/2}cd^{1/2}H_{1,0}H_{1,1/2}^{2}.
\end{align*}

When integrating with respect to the diagonal, we simply use the identity 
  in Lemma~\ref{lemma_simplex}
\begin{equation*}
\int\limits_{\Delta_{3}}
a\sqrt{b}c\sqrt{1 - a - b - c}\dint\la_{3}\gz{a,b,c} 
  = \frac{\Ga\gz{3/2}^{2}\Ga\gz{2}^{2}}{\Gamma(7)}=\frac{\pi}{2880}.
\end{equation*}
Altogether, the volume is
\begin{equation*}
V=H_{1,0}H_{1,1/2}^{2}\frac{\Ga\gz{3/2}^{2}\Ga\gz{2}^{2}}{\Ga\gz{7}} 
=\frac{\pi^{3}}{5760}
\end{equation*}
  so from Equation~\eqref{eq:HSfactor} the Hilbert--Schmidt volume of the state space
  $\MR{4,\text{ex}}$ is
\begin{equation*}
V_{\HS}=\frac{\pi^{3}}{5760}\times \sqrt{2}^{3}\sqrt{4}=\frac{\sqrt{2}\pi^{3}}{1440}.
\end{equation*}

To motivate the computation carried out in Subsection~\ref{subs:offdiagonal}, introduce
  the matrix
\begin{equation*}
J\coloneq\begin{pmatrix}a^{-1/2}&0&0&0\\ 0&b^{-1/2}&0&0\\ 
  0&0&c^{-1/2}&0\\ 0&0&0&d^{-1/2}\end{pmatrix},
\end{equation*}
  and compute
\begin{equation*}
\widetilde{A}\coloneq JAJ^{*}
  =\begin{pmatrix}
1&\frac{x}{\sqrt{ab}}&\frac{y}{\sqrt{ac}}&0\\
\frac{x}{\sqrt{ab}}&1&0&0\\
\frac{y}{\sqrt{ac}}&0&1&\frac{z}{\sqrt{cd}}\\
0&0&\frac{z}{\sqrt{cd}}&1
\end{pmatrix}\eqcolon 
\begin{pmatrix}1&\tilde{x}&\tilde{y}&0\\ \tilde{x}&1&0&0\\ 
  \tilde{y}&0&1&\tilde{z}\\ 0&0&\tilde{z}&1\end{pmatrix}.
\end{equation*}

Since $J$ is invertible, $0\prec A$ if and only if $0\prec \widetilde{A}$.
Let $\NR{4,\text{ex}}$ denote the set of positive matrices of the form of 
  $\widetilde{A}$, and let $V(\NR{4,\text{ex}})$ denote its Euclidean volume.
Changing the variables $(x,y,z)$ to $(\tilde{x},\tilde{y},\tilde{z})$ gives
\begin{equation*}
\dint x\dint y\dint z=ac\sqrt{bd}\dint\tilde{x}\dint\tilde{y}\dint\tilde{z},
\end{equation*}
  therefore
\begin{equation*}
V=\int_{\Delta_{3}}a\sqrt{b}c\sqrt{1-a-b-c}\times V(\NR{4,\text{ex}})\dint\la_{3}(a,b,c)
\end{equation*}
  which is the previous result.

\subsection{More General Results}

In general, we will denote state spaces by $\MK{n}\gz{\mf{I}}$, where 
  $\mf{I} = \gz{I_{2},I_{3},\ldots,I_{n}}$ is the collection of index sets
  determining the zero elements above the diagonal of a matrix in 
  $\MK{n}\gz{\mf{I}}$, that is
\begin{equation*}
\MK{n}\gz{\mf{I}} \coloneq \kz{A\in\MK{n}\setvert{
  \forall i,j\in\sz{n}:\ i\in I_{j} \Rightarrow a_{ij} = 0}}.
\end{equation*}

Based on the previous example, one might notice that after each step in the integration 
  process, two different determinants appear: one that is simply of a next sub-matrix 
  in line, and the other that is selected by the zero elements of the column 
  with respect to which the integration was performed. 
This is a consequence of the determinant identity mentioned earlier,
\begin{equation*}
\det \gz{T_{n - 1}}^{\gz{I^{\comp}}} = \det A^{\gz{I}}\times
  \gz{\det A_{n - 1}}^{n - \abs{I} - 2},
\end{equation*}
  which determines the factors arising from integration over the non-zero entries 
  of the last column, excluding the last diagonal element of the matrix.
T the next integration step, the factor $\det A_{n - 1}$ can be handled directly.
However, the factor $\det A^{\gz{I}}$  is easy to handle only when it either reduces to a 
  product of diagonal elements or coincides with $\det A_{k}$ for some appropriate $k$. 
The latter occurs when $I=\sz{k}$.

In terms of constraints, the two cases can be described as follows. 
Consider, for the moment, $w$ to be the part of the last column of an 
  $n\times n$ matrix lying above the diagonal.
\begin{enumerate}
\item If the first $k$ entries of $w$ are constrained to be zero, 
  i.e., $I_{n}=\sz{k}$, then integration over the remaining non-zero entries 
  gives a factor involving an appropriate power of $\det A_k$.
\item If $\di\det A^{\gz{I_{n}}}=\prod_{i\in I_{n}} a_{i}$ holds, then
  the integration over $w$ gives rise to a product of diagonal elements and 
  a factor involving $\det A_{n-1}$.  
\end{enumerate}

This motivates the study of those cases where the latter determinant is 
  simple enough at each step, and we will refer to the corresponding state spaces
  (and the matrices themselves forming those) as 
  \emph{simply computable by row integration}. 
These essentially entail the cases when any step introduces a determinant that is 
  either diagonal or a leading principal minor. 

In this terminology, an $\MK{n}\gz{\mf{I}}$ state space is simply computable
  by row integration
  if for each $k\in\kz{2,3,\dots,n}$, either $I_{k}=\sz{m}$ for some 
  $0\leq m\leq k-1$, or $\di\det A^{\gz{I_{k}}}=\prod_{i\in I_{k}} a_{i}$ holds.
 
For practical reasons, for state spaces $\MK{n}\gz{\mf{I}}$ which are
  simply computable by row integration we define the set
\begin{equation*}
\mc{J} \coloneq \kz{I_{j}\in\mf{I}
  \setvert{\exists m\in\N:\ I_{j}=\sz{m} }}
\end{equation*}
in order to differentiate between the two cases of determinants mentioned previously. 
To make future expressions compact, we define

\begin{align*}
\nu_{i} &\coloneq \abs{I_{n - i + 1}},\\
\mu_{i} &\coloneq \sum_{I_{j}\in \mc{J}}\chi_{I_{j}}\gz{n - i},\\
\eta_{i} &\coloneq \sum_{I_{j}\in \mf{I}\setminus\mc{J}}\chi_{I_{j}}\gz{n - i}.
\end{align*}

We also introduce the following notation for the dimension of the constrained 
  state space  
\begin{equation*}
\mc{D}_{n}^{\K}\gz{\mf{I}} \coloneq \dim{\MK{n}\gz{\mf{I}}}
  =\frac{d}{2}\gz{n^{2}-n-\sum_{i = 1}^{n}f_{i}}+n-1
\end{equation*}
  and by $\mc{D}_{n}^{\K}$, we naturally mean $\dim{\MK{n}}$.

With these considerations in mind, we reach the following statement.

\begin{theorem}\label{theor_simpcompvol}
Consider  the state space $\MK{n}\gz{\mf{I}}$ which is assumed to
  be simply computable by row integration. 
Denote by $f_{i}$ the total number of zeros in the $i^{\text{th}}$ column of a matrix
  $A\in \MK{n}\gz{\mf{I}}$, 
  let $d$ denote the real dimension of the field $\K$, and define
\begin{equation*}
\Psi_{n}^{\K}\gz{\mf{I}} \coloneq \prod_{i = 1}^{n - 1}
  H_{d\gz{n - i - \nu_{i}},(d/2)\times\gz{i - 1 - \mu_{i}}}.
\end{equation*}
With this notation the volume of this set with respect to the usual Lebesgue 
  measure can be given by
\begin{align*}
V\gz{\MK{n}\gz{\mf{I}}} &= \Psi_{n}^{\K}\gz{\mf{I}}
\times\frac{\di{\prod_{i = 1}^{n}\Ga\gz{\frac{d}{2}\gz{n - 1 - f_{i}} + 1}}}
           {\Ga\gz{\di{\frac{d}{2}}\gz{n^{2} - n - \di{\sum_{i = 1}^{n}f_{i}}} + n}}\\
&= \frac{\Psi_{n}^{\K}\gz{\mf{I}}}{\Gamma\gz{\mc{D}_{n}^{K}\gz{\mf{I}}+1}}
  \times\prod_{i = 1}^{n}\Gamma\gz{\frac{d}{2}\gz{n - 1 - f_{i}} + 1}.
\end{align*}
\end{theorem}

\begin{proof}
To shorten some of the formulas and the calculations needed for the proof, we will prove 
  the statement only for the complex case. 
Suppose that $A\in\MC{n}\gz{\mf{I}}$, and just as in the previous example, we 
  determine the volume by integrating with respect to all matrix elements while obeying 
  the constraints set by positive definiteness and unit trace. 
Proceeding with the proof, as usual, we perform the integration with respect to the 
  elements of the last column while keeping everything else fixed. 
We get
\begin{align*}
V\gz{A_{n - 1}} &= 
  \int\limits_{\E_{2n-2\abs{I_{n}}-2}^{\C}\gz{\gz{T_{n - 1}}^{\gz{I_{n}^{\comp}}},
  a_{n}\det A_{n - 1}}}
\hskip-55pt \dint\la_{2n - 2\abs{I_{n}} - 2}\gz{x^{\gz{n,I_{n}^{\comp}}}}\\
&=\frac{\gz{a_{n}\det A_{n-1}}^{n-\abs{I_{n}}-1}}
       {\det \gz{T_{n - 1}}^{\gz{I_{n}^{\comp}}}}
  H_{2n - 2\abs{I_{n}} - 2,0}\\
&= a_{n}^{n - \abs{I_{n}} - 1}\det A_{n - 1}\gz{\det A^{\gz{I_{n}}}}^{-1}
  H_{2n - 2\abs{I_{n}} - 2,0}.
\end{align*}

At this point, we have to elaborate on the nature of $\det A^{\gz{I_{n}}}$. 
We previously mentioned that there are two cases to consider, which gives us
\begin{equation*}
\det A^{\gz{I_{n}}} = \begin{cases}
\di\prod_{i\in I_{n}}a_{i}, & \text{if}\ I_{n}\notin\mc{J}\\
\det A_{\abs{I_{n}}}, & \text{if}\ I_{n}\in\mc{J}.
\end{cases}
\end{equation*}

The second of these essentially means that all the zeros are 
  at the top of the column, which contains the special case $\abs{I_{n}} = n - 1$;
  that is, the whole column is set to zero. 
This, of course, means that the integral is simply $1$. Another special case is when 
  $I_{n} = \emptyset$; that is, there are no zeros in the column. 
In this case, we can simply set $\det A^{\gz{I_{n}}} = 1$.\\
It is true in general, that if $A^{\gz{I_{j}}} = \Diag\gz{A^{\gz{I_{j}}}}$ for 
  some $j\in\kz{2,3,\ldots,n}$, then only a factor of $\di\prod_{i\in I_{j}}a_{i}^{-1}$ 
  is introduced that can be treated as a constant, and we only need to take these into
  consideration when integrating with respect to the diagonal of $A$.

On the other hand, if $I_{j}\in\mc{J}$, then a factor of 
  $\gz{\det A_{\abs{I_{n}}}}^{-1}$ is introduced. 
Trivially, every instance of this factor reduces the final exponent of the 
  determinant of $A_{\abs{I_{j}}}$ by $1$, and due to the nature of the integration
  process, the exponents of the minors of $A_{\abs{I_{j}}}$ gets reduced by the same
  amount as well. 
Note that, if the state space would not contain any constraint, then the 
  exponents of the determinants would simply increase by $1$ during each step.

Based on these arguments, we may conjecture that after the $k^{\text{th}}$ step, 
  we obtain a factor of
\begin{equation*}
H_{n - k - \nu_{k}, k - 1 - \mu_{k}}.
\end{equation*}

The first index of $H$ is trivial, it is the dimension of the integral. 
Supposing that the above formula is true, we may express the result of the 
  $k^{\text{th}}$ step (omitting the diagonal elements) as
\begin{equation*}
V\gz{A_{n - k}} \propto\gz{\det A_{n - k}}^{k - \mu_{k + 1}}
  \prod_{i = 1}^{k}H_{n - i - \nu_{i}, i - 1 - \mu_{i}}.
\end{equation*}

We have confirmed this to be true for the $k = 1$ case. 
Supposing that it is true for any $k$, we obtain for $k + 1$ specifically that
\begin{align*}
& \int\limits_{\E_{2n-2k-2\abs{I_{n-k}}-2}^{\C}
  \gz{\gz{T_{n-k-1}}^{\gz{I_{n - k}^{\comp}}},a_{n - k}\det A_{n - k - 1}}}
  \hskip-90pt V\gz{A_{n - k}}\dint\la_{2n - 2k  - 2\abs{I_{n - k}} - 2}
  \gz{x^{\gz{n - k - 1, I_{n - k}^{\comp}}}}\\
&\propto \frac{\gz{\det A_{n - k - 1}}^{n - 1 - \abs{I_{n - k}} - \mu_{k + 1}}}
              {\det \gz{T_{n - k - 1}}^{\gz{I_{n - k}^{\comp}}}}
  \prod_{i = 1}^{k + 1}H_{2n - 2i - 2\nu_{i}, i - 1 - \mu_{i}}\\
&=\frac{\gz{\det A_{n - k - 1}}^{n - 1 - \abs{I_{n - k}} - \mu_{k + 1}}}
       {\det A^{\gz{I_{n-k}}}\gz{\det A_{n-k-1}}^{n-k-2-\abs{I_{n - k}}}}
  \prod_{i = 1}^{k + 1}H_{2n - 2i - 2\nu_{i}, i - 1 - \mu_{i}}\\
&=\frac{\gz{\det A_{n - k - 1}}^{k + 1 - \mu_{k + 1}}}
       {\det A^{\gz{I_{n - k}}}}
  \prod_{i = 1}^{k + 1}H_{2n - 2i - 2\nu_{i}, i - 1 - \mu_{i}}\\
&=\gz{\det A_{n - k - 1}}^{k + 1 - \mu_{k + 2}}
  \prod_{i = 1}^{k + 1}H_{2n - 2i - 2\nu_{i}, i - 1 - \mu_{i}} 
  \propto V\gz{A_{n - k - 1}}.
\end{align*}

In the last step, we take advantage of the fact that if $\abs{I_{n - k}} = n - k - 1$, 
  then we have to subtract $1$ from the exponent of $\det A_{n - k - 1}$, 
  and $\mu_{k + 1} + 1 = \mu_{k + 2}$. 
Otherwise we subtract 0 and it still holds that $\mu_{k + 1} = \mu_{k + 2}$. 
Thus, we have proven our induction hypothesis.

From the above reasoning it is apparent, that the monomial formed by the 
  diagonal elements is
\begin{equation*}
\prod_{i = 1}^{n}a_{n - i + 1}^{n - \nu_{i} - \mu_{i} - 1}.
\end{equation*}
However, we still need to account for diagonal elements arising due to the introduction of diagonal sub-matrices. This gives
\begin{equation*}
\prod_{i = 1}^{n}a_{n - i + 1}^{n - \nu_{i} - \mu_{i} - \eta_{i} - 1}.
\end{equation*}
Notice that $\nu_{i}$ is the number of zeros above the diagonal of $A$ in the 
  $\gz{n - i + 1}^{\text{th}}$ column (obviously, this is meaningless for $i = n$, 
  and we can freely set $\nu_{n} = 0$). 
Similarly, $\mu_{i} + \eta_{i}$ is just the number of zeros above the diagonal of $A$ 
  in the $\gz{n - i + 1}^{\text{th}}$ row. 
That is, $\nu_{i} + \mu_{i} + \eta_{i} = f_{n - i + 1}$ is just the total number 
  of zeros in a given column.

Finally, to obtain the formula for the volume we have to compute the integral
\begin{equation*}
\int\limits_{\Delta_{n - 1}}\prod_{i = 1}^{n}a_{i}^{n - f_{i} - 1}
  \dint\la_{n - 1}\gz{a_{1},a_{2},\ldots,a_{n - 1}}.
\end{equation*}
The result is known due to Lemma~\ref{lemma_simplex}. 
Thus, we conclude our line of reasoning.
\end{proof}

Another useful formula can be obtained for the expected value of the function 
  ${\det}^{\alpha}$ for some $\alpha\in\Rp$, which fact we will use later on in  
  Section~\ref{sec_block}. 
We omit the proof for this statement as it is completely identical to that of 
  Theorem~\ref{theor_simpcompvol}.

\begin{theorem}\label{theor_detexpval}
Consider the state space $\MK{n}\gz{\mf{I}}$, which is assumed to be simply computable
  by row integration.  
Denote by $f_{i}$ the total number of zeros in the $i^{\text{th}}$ column of a matrix
  $A\in \MK{n}\gz{\mf{I}}$, 
  let $d$ denote the real dimension of the field $\K$, and for a parameter 
  $\alpha\in\Rp$ define
\begin{equation*}
    \Psi_{n}^{\K}\gz{\mf{I}, \alpha} \coloneq \prod_{i = 1}^{n - 1}
  H_{d\gz{n-i-\nu_{i}},\gz{d/2}\times
  \gz{i-1-\mu_{i}}+\alpha}.
\end{equation*}
For the integral of the function ${\det}^{\alpha}$ on $\MK{n}\gz{\mf{I}}$ we have
\begin{align}
&\int\limits_{\MK{n}\gz{\mf{I}}}{\det}^{\alpha}\dint\la_{\mc{D}_{n}^{\K}\gz{\mf{I}}}\\
  &\hskip10pt=\frac{\Psi_{n}^{\K}\gz{\mf{I}, \alpha}}
                   {\Gamma\gz{\mc{D}_{n}^{\K}\gz{\mf{I}}+1+ \alpha}}\times
  \di\prod_{i=1}^{n}\Gamma\gz{\frac{d}{2}(n-1-f_{i})+1+\alpha}\\
&\hskip10pt\eqcolon W\gz{\MK{n}\gz{\mf{I}},{\det}^{\alpha}}.
\end{align}
\end{theorem}

The volume of the constrained state space for $\alpha=0$ follows directly 
  from the preceding theorem. 
The motivation for also computing the integrals of different powers of the 
  determinant function will become clear only in
  Theorem~\ref{theor_sumofstatespaceswithCmatrix}.

\subsection{Decomposition of the State Space to Diagonal and Off-Diagonal Elements}
\label{subs:offdiagonal}

We introduce the aforementioned decomposition for the state space. 
Based on previous arguments, the reader might already suspect that the treatment of 
  diagonal and off-diagonal elements can be separated. 
This is indeed the case, as the diagonal elements only appear as parameters during
  integrating with respect to the off-diagonal ones, and as such they may be eliminated 
  with suitable integral transformations.

\begin{definition}
For a state space $\MK{n}\gz{\mf{I}}$, where 
  $\mf{I} = \gz{I_{2},I_{3},\ldots,I_{n}}$ is the collection of index sets
  determining the zero elements above the diagonal of a matrix in 
  $\MK{n}\gz{\mf{I}}$, define the corresponding off-diagonal space as
\begin{equation*}
\NK{n}\gz{\mf{I}} \coloneq \kz{A\in\K^{n\times n}\setvert{A = A^{*},\ 
  A \succ 0,\ \forall i,j\in\sz{n}: a_{i}=1,\ i\in I_{j} \Rightarrow a_{ij} = 0}}.
\end{equation*}
\end{definition}

\begin{lemma}
\label{lemma_offdiagonaltimesdiagonal}
Consider the state space $\MK{n}\gz{\mf{I}}$, for some $n\in\N, n \geq 2$. 
Denote by $f_{i}$ the total number of zeros in the $i^{\text{th}}$ column of matrices
  in $\MK{n}\gz{\mf{I}}$.
Define
\begin{equation*}
\alpha_{i} \coloneq \frac{\dim\K}{2}\gz{n - f_{i} - 1}
\end{equation*}
and 
\begin{equation}
\label{eq:deltafactor}
\delta^{\K}_{n}\gz{\mf{I}}\coloneq\frac{\di{\prod_{i = 1}^{n}\Ga\gz{\alpha_{i} + 1}}}
  {\Ga\gz{\di{\sum_{i = 1}^{n}\alpha_{i}} + n}}.
\end{equation}
The volume of this state space is
\begin{equation}
\label{eq:volequalsoffvoltimesdelta}
V\gz{\MK{n}\gz{\mf{I}}} = V\gz{\NK{n}\gz{\mf{I}}}\times\delta^{\K}_{n}\gz{\mf{I}}.
\end{equation}
\end{lemma}
\begin{proof}
As it was done at the end of Subsection~\ref{subs:example}, for every state 
  $A\in\MK{n}\gz{\mf{I}}$ we can define the diagonal matrix 
  $J=\Diag\gz{a_{1}^{-1/2},a_{2}^{-1/2},\dots,a_{n}^{-1/2}}$
  and map $A$ to $\widetilde{A}=JAJ^{*}$.
The map 
\begin{equation*}
\MK{n}\gz{\mf{I}}\to\NK{n}\gz{\mf{I}}\qquad A\mapsto \widetilde{A}
\end{equation*}
  has Jacobian $\di\prod_{i = 1}^{n}a_{i}^{\alpha_{i}}$, which can be shown through
  simple variable changes during the integration process.
According to Lemma~\ref{lemma_det_simple} the integration over the diagonal 
  elements results the $\delta$ factor.
\begin{equation*}
\int\limits_{\Delta_{n - 1}}\prod_{i = 1}^{n}a_{i}^{\alpha_{i}}
  \dint\la_{n - 1}\gz{a_{1},a_{2},\ldots,a_{n - 1}}=
\delta^{\K}_{n}\gz{\mf{I}}
\end{equation*}
\end{proof}

This result is quite remarkable, since it means that we can generally describe 
  the volume of the diagonal elements, but the need for an expression of 
  $V\gz{\NK{n}\gz{\mf{I}}}$ remains. 
It is also noteworthy, that the diagonal volume term is simply a function of 
  $f_{1},f_{2},\ldots,f_{n}$, that is, the total number of zeros in each column.

\section{Discussion of the General Case}

Now, we move onto investigating the problem in the more general setting, 
  where we do not impose any constraints on the nature of $\det A^{\gz{I_{j}}}$.
We will see that the problem is highly non-trivial when approaching it with our current 
  set of tools.

Before commencing, we will need another slight modification to 
  Lemma~\ref{lemma_det_simple}. 
Once again, we omit the proof as it is a somewhat elementary proposition from linear 
  algebra.

\begin{lemma}\label{lemma_det_adv}
Consider some index sets $I,J\subseteq\sz{n - 1}$ and their complements $I^{\comp}$ and 
  $J^{\comp}$. 
Suppose that the matrix $A\in\MK{n}$ is such that $\forall i\in I: a_{ni} = a_{in} = 0$. 
Consider the matrix $A^{\gz{J}}\in\K^{\abs{J}\times\abs{J}}$ and the vector 
  $x^{\gz{n, I^{\comp}\cap J}}\in\K^{\abs{I^{\comp}\cap J}}$. 
For the former, we define the matrix 
  $T^{\gz{J}} \coloneq \det A^{\gz{J}}\times\gz{A^{\gz{J}}}^{-1}$. 
Then the identity
\begin{equation*}
\det A^{\gz{J\cup\kz{n}}} = a_{n}\det A^{\gz{J}} - \scal{x^{\gz{n, I^{\comp}\cap J}}, 
  \gz{T^{\gz{J}}}^{\gz{I^{\comp}\cap J}}x^{\gz{n, I^{\comp}\cap J}}}.
\end{equation*}
  holds. 
Furthermore, we also have that
\begin{equation*}
\det \gz{T^{\gz{J}}}^{\gz{I^{\comp}\cap J}} = \det A^{\gz{I\cap J}}
  \times\gz{\det A^{\gz{J}}}^{\abs{J} - \abs{I\cap J} - 1}.
\end{equation*}
\end{lemma}

Now, we will present an attempt at deriving a general formula for the volume of 
  a state space with constraints. 
As usual, we will perform the calculation considering the complex case.\

Consider the matrix $A\in\C^{n\times n}$, alongside the series of ordered index sets
  consisting of $I_{j}\subseteq\sz{j - 1}$ for $j = 2,3,\ldots,n$. 
For every set $I_{j}$ and index $i\in I_{j}$, we set the matrix elements 
  $a_{ij} = a_{ji}$ to zero. 
Naturally, for $A$ to represent a quantum state, it is imperative that it is a
  self-adjoint positive definite matrix of unit trace. 
Let us denote the collection of such matrices as $\MC{n}\gz{I_{2},I_{3},\ldots,I_{n}}$. 
We proceed with the calculation in accordance with previous ones. 
Thus,
\begin{align*}
V\gz{A_{n - 1}} &= 
  \int\limits_{\E_{2n - 2\abs{I_{n}} - 2}^{\C}\gz{\gz{T_{n -1}}^{\gz{I_{n}^{\comp}}},
  a_{n}\det A_{n - 1}}}\hskip-55pt \dint\la_{2n - 2\abs{I_{n}} - 2}
  \gz{x^{\gz{n,I_{n}^{\comp}}}}\\
&= a_{n}^{n - \abs{I_{n}} - 1}\det A_{n - 1}\gz{\det A^{\gz{I_{n}}}}^{-1}
  H_{2n - 2\abs{I_{n}} - 2,0}.
\end{align*}

For simplicity, suppose that we have a $1\leq k\leq n-3$ parameter such that
\begin{equation}
\label{eq:GenCase_conditionforindexset}
I_{n-1},I_{n-2},\ldots,I_{n-k}\subseteq\sz{n-k-1}
\quad\mbox{and}\quad n-k\in I_{n}\subseteq\sz{n-k}.
\end{equation}
Of course, this assumption simplifies the calculation somewhat, but we will see 
  that even with this simplification in mind, we cannot hope to calculate 
  the volume of the state space in the most general case. 
The condition means that when integrating with respect to the
  $n$-th, $(n-1)$-th, ..., and $(n+1-k)$-th columns of the matrix,
  we do not need to take into account the factors
  $\det A^{\gz{I_{n}}},\det A^{\gz{I_{n-1}}},\ldots,\det A^{\gz{I_{n+1-k}}}$. 
Then, we have by simple induction that
\begin{equation*}
V\gz{A_{n-k}} =\gz{\det A_{n - k}}^{k}\prod_{i=1}^{k}
  \frac{a_{n-i+1}^{n - 1 - \nu_{i}}}{\det A^{\gz{I_{n - i + 1}}}}
  H_{2n - 2i - 2\nu_{i},i - 1}.
\end{equation*}
Condition \eqref{eq:GenCase_conditionforindexset} guarantees that
   among submatrices $A^{\gz{I_{n}}},A^{\gz{I_{n-1}}},\ldots,A^{\gz{I_{n+1-k}}}$,
   only $A^{\gz{I_{n}}}$ that contains entries from the $(n-k)$-th column.
At this point, we make use of Lemma~\ref{lemma_det_zeros} and the freshly introduced
 Lemma~\ref{lemma_det_adv} to obtain
\begin{align*}
\det A_{n-k}&=a_{n-k}\det A_{n-k-1}-\scal{x^{\gz{n-k,I_{k+1}^{\comp}}},
  \gz{T_{n - k - 1}}^{\gz{I_{k + 1}^{\comp}}}x^{\gz{n - k, I_{k + 1}^{\comp}}}}\\
&\eqcolon \varrho - \scal{y, Ty},
\end{align*}
and
\begin{align*}
\det A^{\gz{I_{n}}} &= a_{n - k}\det A^{\gz{I_{n}\setminus\kz{n - k}}} \\
&- \scal{x^{\gz{n - k, I_{k + 1}^{\comp}\cap I_{n}}},
  \gz{T^{\gz{I_{n}\setminus\kz{n - k}}}}^{\gz{I_{k + 1}^{\comp}\cap I_{n}}}
  x^{\gz{n - k, I_{k + 1}^{\comp}\cap I_{n}}}}\\
&\eqcolon \varrho_{2} - \scal{y_{2}, T_{2}y_{2}}.
\end{align*}

Here, we introduce some new notation to relieve ourselves from the usage of a rather 
  decorative collection of indices. 
We also introduce $l_{1} \coloneq \abs{I_{k + 1}^{\comp}\cap I_{n}^{\comp}}$ and 
  $l_{2} \coloneq I_{k + 1}^{\comp}\cap I_{n}$.
Now the integral of $V\gz{A_{n - k}}$, up to some proportionality constant, 
  may be written as
\begin{align*}
\mc{V}=
\int\limits_{\E_{l_{1} + l_{2}}^{\C}\gz{T, \varrho}}&
  \frac{\gz{\varrho - \scal{y, Ty}}^{k}}{\varrho_{2} - \scal{y_{2}, T_{2}y_{2}}}
  \dint\la_{l_{1} + l_{2}}\gz{y}\\
&= \int\limits_{\B\gz{l_{1} + l_{2},1}}
  \frac{\varrho^{l_{1} + l_{2} + k}\gz{1 - \norm{\tilde{y}}^{2}}^{k}}
  {\det T\times\gz{\varrho_{2}- \varrho\scal{\tilde{y}_{2},\tilde{T}_{2}\tilde{y}_{2}}}}
  \dint\la_{l_{1} + l_{2}}\gz{\tilde{y}},
\end{align*}\label{eq_diag}
where we have performed the diagonalization of the numerator. 

Notice that we may separate the integral into two parts: the inner part 
  is performed with respect to the elements of the vector $\tilde{y}$ that are not 
  present in $\tilde{y}_{2}$ (denoted by $\tilde{y}_{1}$), 
  and the outer one is taken with respect to the elements of the latter vector. 
As our original matrix is positive definite, all its principal minors should be greater 
  than zero. 
As a consequence, the vector $\tilde{y}_{2}$ should lie in the ellipsoidal region 
  determined by the term in the denominator of the above integrand. 
Thus, with the notation 
  $D = \E_{l_{2}}^{\C}\gz{\varrho\tilde{T}_{2},\varrho_{2}} \cap \B\gz{l_{2}, 1}$
  we have
\begin{align*}
\mc{V}&=\frac{\varrho^{l_{1} + l_{2} + k}}{\det T}\int\limits_{D}
  \int\limits_{\B\gz{l_{1},\sqrt{1 - \norm{\tilde{y}_{2}}^2}}}
  \frac{\gz{1 - \norm{\tilde{y}_{1}}^{2} - \norm{\tilde{y}_{2}}^{2}}^{k}}
       {\varrho_{2} - \varrho\scal{\tilde{y}_{2},\tilde{T}_{2}\tilde{y}_{2}}}
  \dint\la_{l_{1}}\gz{\tilde{y}_{1}}\dint\la_{l_{2}}\gz{\tilde{y}_{2}}\\
&= F_{l_{1} - 1}\frac{\varrho^{l_{1} + l_{2} + k}}{\det T}\int\limits_{D}
  \int\limits_{0}^{\sqrt{1 - \norm{\tilde{y}_{2}}^2}}
  \frac{\gz{1 - \norm{\tilde{y}_{2}}^{2} - r^{2}}^{k}}
       {\varrho_{2} - \varrho\scal{\tilde{y}_{2},\tilde{T}_{2}\tilde{y}_{2}}}
  r^{l_{1} - 1}\dint r\dint\la_{l_{2}}\gz{\tilde{y}_{2}}\\
&= F_{l_{1} - 1}\frac{\varrho^{l_{1} + l_{2} + k}}{\det T}\int\limits_{D}
  \frac{\gz{1 - \norm{\tilde{y}_{2}}^{2}}^{l_{1} + k}}
       {\varrho_{2} - \varrho\scal{\tilde{y}_{2},\tilde{T}_{2}\tilde{y}_{2}}}
  \int_{0}^{1}\gz{1 - R^{2}}^{k}R^{l_{1} - 1}\dint R\dint\la_{l_{2}}\gz{\tilde{y}_{2}}\\
&= H_{l_{1},k}\frac{\varrho^{l_{1} + l_{2} + k}}{\det T}\int\limits_{D}
  \frac{\gz{1 - \norm{\tilde{y}_{2}}^{2}}^{l_{1} + k}}
       {\varrho_{2} - \varrho\scal{\tilde{y}_{2},\tilde{T}_{2}\tilde{y}_{2}}}
  \dint\la_{l_{2}}\gz{\tilde{y}_{2}},
\end{align*}
  where in the first step, we have utilized Lemma~\ref{lemma_norm}.
 
Now it has become apparent that the integral above is highly non-trivial 
  due to the rather exotic nature of the integration domain. 
However, there are some special cases when the integral can be simplified considerably. 
One of these is when we can perform the simultaneous diagonalization of the numerator 
  and the denominator in~\eqref{eq_diag}. 
Due to lacking any universality, we won't bother with further analysis of this. 

It is therefore of particular interest to investigate whether the domain $D$ 
  is given by either $D = \B\gz{l_{2}, 1}$ or 
  $D = \E_{l_{2}}^{\C}\gz{\varrho\tilde{T}_{2},\varrho_{2}}$. 
Let us inspect the former in detail. 
We motivate this by that it provides a simpler integration domain, but we will soon 
  confirm it to be true. 
We need to prove that 
  $\B\gz{l_{2}, 1}\subset\E_{l_{2}}^{\C}\gz{\varrho\tilde{T}_{2},\varrho_{2}}$, 
  that is $\forall x:\norm{x} < 1$ it should hold that 
\begin{equation*}
\varrho\scal{x,\tilde{T}_{2}x} < \varrho_{2}.
\end{equation*}

\noindent This is equivalent to
\begin{equation*}
\varrho\Lambda_{\text{max}}\gz{\tilde{T}_{2}} < \varrho_{2} 
  \Leftrightarrow 
\Lambda_{\text{max}}\gz{\tilde{T}_{2}}
  <\frac{\det A^{\gz{I_{n}\setminus\kz{n - k}}}}{\det A_{n - k - 1}},
\end{equation*}
where $\Lambda_{\text{max}}$ denotes the largest eigenvalue of a given matrix. 
Notice that
\begin{align*}
\Lambda_{\text{max}}\gz{\tilde{T}_{2}} = \Lambda_{\text{max}}\gz{T_{2}} 
&= \Lambda_{\text{max}}
  \gz{\gz{T^{I_{n}\setminus\kz{n - k}}}^{\gz{I_{k + 1}^{\comp}\cap I_{n}}}} \\
&< \Lambda_{\text{max}}\gz{T^{I_{n}\setminus\kz{n - k}}}
  = \frac{\det A^{\gz{I_{n}\setminus\kz{n - k}}}}
         {\Lambda_{\text{min}}\gz{\det A^{\gz{I_{n}\setminus\kz{n - k}}}}},
\end{align*}
where for the first equality we used the invariance of the eigenvalues under coordinate
  transformation, the second one is just the definition of $T_{2}$, 
  the inequality is due to Cauchy interlacing, 
  and the last equation uses the definition of the matrix $T^{I_{n}\setminus\kz{n - k}}$. 
This means that for the containment 
  $\B\gz{l_{2}, 1}\subset\E_{l_{2}}^{\C}\gz{\varrho\tilde{T}_{2},\varrho_{2}}$ to be true, we need to show that
\begin{equation*}
\Lambda_{\text{min}}\gz{A^{\gz{I_{n}\setminus\kz{n - k}}}} \geq \det A_{n - k - 1}.
\end{equation*}

Notice that due to $I_{n}\subseteq\sz{n - k}$, 
  the matrix $A^{\gz{I_{n}\setminus\kz{n - k}}}$ 
  is a principal matrix of $\det A_{n - k - 1}$. 
Thus, Cauchy interlacing gives us
\begin{equation*}
\Lambda_{\text{min}}\gz{A^{\gz{I_{n}\setminus\kz{n - k}}}} \geq  \Lambda_{\text{min}}\gz{\det A_{n - k - 1}} > \det A_{n - k - 1},
\end{equation*}
where the second inequality is due to $A$ being a density matrix thus, 
  every principal matrix has eigenvalues lying in $\left]0,1\right[$. 
Thus, we have proven that the unit ball is inside the ellipsoid, and our integral is
\begin{equation*}
\mc{V}=
H_{l_{1},k}\frac{\varrho^{l_{1} + l_{2} + k}}{\det T}
  \int\limits_{\B\gz{l_{2}, 1}}
  \frac{\gz{1 - \norm{\tilde{y}_{2}}^{2}}^{l_{1} + k}}
       {\varrho_{2} - \varrho\scal{\tilde{y}_{2},\tilde{T}_{2}\tilde{y}_{2}}}
\dint\la_{l_{2}}\gz{\tilde{y}_{2}}.
\end{equation*}

The integral can be evaluated through a rather lengthy calculation, 
  the details of which are omitted since they are not needed in what follows. 
We present only the final result.

Let $\Lambda_1,\Lambda_2,\ldots,\Lambda_{l_2}$ denote the eigenvalues of the matrix
  $\tilde{T}_{2}$.
For $k\in\N$, we define the complete homogeneous symmetric polynomial of degree $k$ 
  in these variables by
\begin{equation*}
h_{k}\gz{\Lambda_{1},\Lambda_{2},\ldots,\Lambda_{l_{2}}}\coloneq
  \sum_{1\leq i_{1}\leq i_{2}\leq\dots\leq i_{k}\leq l_{2}}
  \Lambda_{i_{1}}\Lambda_{i_{2}}\dots\Lambda_{i_{k}},
\end{equation*}
and for $q\in\R$ and $k\in\N$, we define the rising factorial by
  $\di q^{(k)}\coloneq\prod_{i=0}^{k-1}(q+i)$.

With this notation the integral evaluates to
\begin{equation*}
\mc{V}=
H_{l_{1} - 1,k}\frac{\varrho^{l_{1} + l_{2} + k}\pi^{l_{2}}\Ga\gz{l_{1} + k + 1}}
                    {\gz{\det T}\varrho_{2}\Ga\gz{l_{1} + l_{2} + k + 1}}
\sum_{k =0}^{\infty}
\frac{k!h_{k}\gz{\Lambda_{1},\Lambda_{2},\ldots,\Lambda_{l_{2}}}}
     {\gz{l_{1} + l_{2} + k + 1}_{k}} \gz{\frac{\varrho}{\varrho_{2}}}^{k}.
\end{equation*}

It is apparent that the resulting expression is highly non-trivial, 
  and we must emphasize that this is not the final result either; 
  we would have to integrate this in the following step. 
It is also not general, since we have made a simplifying assumption 
  to perform this calculation.

\section{Further Results Using Block Matrices}\label{sec_block}
\subsection{Volume Computation on the Unit Ball in the Operator Norm}

We introduce another method for computing the volume of the state space, 
  where we utilize block matrices of the form
\begin{equation*}
    A = \begin{pmatrix}
        D_{1} & C \\
        C^{\ast} & D_{2}
    \end{pmatrix},
\end{equation*}
where $D_{1}\in\K^{n\times n}$ and $D_{2}\in\K^{m\times m}$ are self-adjoint 
  positive definite  matrices, and $C\in\K^{n\times m}$, and $C^{\ast}\in\K^{m\times n}$ 
  is its Hermitian adjoint. 
We will need the following lemma to take advantage of the positive definite property.

\begin{lemma}
For an arbitrary matrix $A\in\K^{n\times n}$, the equivalence 
\begin{equation*}
A^{*}A \prec I \Leftrightarrow \norm{A} < 1
\end{equation*}
is satisfied. Here, $\norm{\cdot}$ denotes the usual operator norm.
\end{lemma}
\begin{proof}
The proof is elementary.
\end{proof}

We will also need the unit ball in the operator norm.

\begin{definition}
We define the unit ball in the operator norm for some matrix space 
  $\K^{n\times m}$ as the set
\begin{equation*}
\B_{1}\gz{\K^{n\times m}} \coloneq \kz{A\in\K^{n\times m}\setvert{\norm{A} < 1}},    
\end{equation*}
  and we denote the volume of this set by $V\gz{\B_{1}\gz{\K^{n\times m}}}$.
\end{definition}

Now we can state the following.

\begin{lemma}\label{block_vol_decomp}
Consider some arbitrary self-adjoint positive definite matrices $D_{1}\in\K^{n\times n}$ 
  and $D_{2}\in\K^{m\times m}$ along with the corresponding matrix space
\begin{equation*}
T\gz{D_{1},D_{2}} = \kz{C\in\K^{n\times m}
\setvert{0 \prec A = \begin{pmatrix}
D_{1} & C \\
C^{*} & D_{2}
\end{pmatrix}}}.
\end{equation*}
For every parameter $\alpha\in\Rpn$ we have
\begin{equation}
\int\limits_{C\in T\gz{D_{1},D_{2}}}\hskip-20pt
  {\det}^{\alpha}\begin{pmatrix} D_{1} & C \\ C^{*} & D_{2} \end{pmatrix}
   \dint\la_{dnm}(C)
 =\gz{\det D_{1}}^{\alpha+\frac{md}{2}} \gz{\det D_{2}}^{\alpha+\frac{nd}{2}}
 \mu(n,m,\alpha),
\end{equation}
  where
\begin{equation}
\mu(n,m,\alpha)=\hskip-10pt\int\limits_{\widetilde{C}\in\B_{1}\gz{\K^{m\times n}}}
  \hskip-20pt{\det}^{\alpha}\gz{1-\widetilde{C}^{*}C}
  \dint\la_{dnm}(\widetilde{C}).
\end{equation}
In the case $\alpha=0$, we have that the Lebesgue measure of 
  the set $T\gz{D_{1},D_{2}}$ is 
\begin{equation*}
V\gz{T\gz{D_{1},D_{2}}} = \gz{\det D_{1}}^{\frac{md}{2}}
  \gz{\det D_{2}}^{\frac{nd}{2}}V\gz{\B_{1}\gz{\K^{n\times m}}}.
\end{equation*}
\end{lemma}
\begin{proof}
First, we note that since the matrices $D_{1}$ and $D_{2}$ are invertible, 
  using a factorization 
  involving the Schur complement results in the following determinant equality.
\begin{align*}
\det\begin{pmatrix} D_{1} & C \\ C^{*} & D_{2} \end{pmatrix}
  &=\gz{\det D_{1}}\det\gz{D_{2}-C^{*}D_{1}^{-1}C}\\
  &=\gz{\det D_{1}}\gz{\det D_{2}}\det\gz{1-D_{2}^{-1/2}C^{*}D_{1}^{-1}CD_{2}^{-1/2}}
\end{align*}
For $B\in\K^{n\times n}$, we introduce the left and right 
  multiplication operators
\begin{align*}
&\Lm{B}:\K^{n\times k}\to \K^{n\times k}\qquad X\mapsto BX\\
&\Rm{B}:\K^{k\times n}\to \K^{k\times n}\qquad X\mapsto XB. 
\end{align*}
These operators satisfy
\begin{equation*}
\det\Lm{B} = \det\Rm{B} = \gz{\det B}^{dk}
\end{equation*}
  if we regard the spaces of complex matrices as real vector spaces.
Using the map
\begin{align*}
\eta_{D_{1},D_{2}}:&\K^{n\times m}\to \K^{n\times m}\\
&A\mapsto\gz{\Lm{D_{1}^{-1/2}}\circ\Rm{D_{2}^{-1/2}}}\gz{A} 
  = D_{1}^{-1/2} A D_{2}^{-1/2},
\end{align*} 
we obtain that for any matrix $C\in\K^{n\times m}$, the chain of equivalences
\begin{equation}
\label{eq:equivalencesinblocklemma}
C\in T\gz{D_{1},D_{2}}\ \Leftrightarrow\ 
  \eta_{D_{1},D_{2}}\gz{C}\eta_{D_{1},D_{2}}\gz{C}^{*} < I \Leftrightarrow\ 
  \norm{\eta_{D_{1},D_{2}}\gz{C}} < 1
\end{equation}
holds. 
Now, we may perform the integral transformation involving the variable change
   $\widetilde{C}=\eta_{D_{1},D_{2}}(C)$. 
This yields
\begin{align*}
\int\limits_{C\in T\gz{D_{1},D_{2}}}\hskip-20pt
  &{\det}^{\alpha}\begin{pmatrix} D_{1} & C \\ C^{*} & D_{2} \end{pmatrix}
   \dint\la_{dnm}(C)=\\
&=\hskip-7pt \int\limits_{{C\in T\gz{D_{1},D_{2}}}}
  \hskip-20pt \gz{\det D_{1}}^{\alpha}
  \gz{\det D_{2}}^{\alpha}
  {\det}^{\alpha}\gz{1-D_{2}^{-1/2}C^{*}D_{1}^{-1}CD_{2}^{-1/2}}
  \dint\la_{mnd}\gz{C}\\
&=\hskip-7pt \int\limits_{\widetilde{C}\in \B_{1}\gz{\K^{m\times n}}}
  \hskip-20pt \gz{\det D_{1}}^{\alpha+\frac{md}{2}}
  \gz{\det D_{2}}^{\alpha+\frac{nd}{2}}
  {\det}^{\alpha}\gz{1-\widetilde{C}^{*}\widetilde{C}}
\dint\la_{mnd}\gz{\widetilde{C}}\\
&= \gz{\det D_{1}}^{\alpha+\frac{md}{2}}\gz{\det D_{2}}^{\alpha+\frac{nd}{2}}
  \mu(n,m,\alpha).
\end{align*}
\end{proof}

Now we compute the integral of the function ${\det}^{\alpha}$ on the space 
  $\MK{n + m}$ by expressing its elements in the block matrix form 
  $\di \begin{pmatrix} D_{1} & C \\ C^{*} & D_{2} \end{pmatrix}$ of the states.
In accordance with previously introduced notation, enforcing the condition 
  $\Tr D_{1} + \Tr D_{2} = 1$ and integrating with respect 
  to the diagonal blocks, we have for the integral
\begin{align*}
&\int\limits_{0}^{1}\hskip-5pt\int\limits_{\btop{D_{1}\in\MK{n},}{D_{2}\in\MK{m}}}
  \int\limits_{C\in T\gz{D_{1},D_{2}}}\hskip-20pt
  {\det}^{\alpha}\begin{pmatrix} tD_{1} & C \\ C^{*} & (1-t)D_{2} \end{pmatrix}\\
&\hskip5cm  \dint\la_{dnm}(C)\dint\la_{\mc{D}_{n}^{\K}}\gz{tD_{1}}
  \dint\la_{\mc{D}_{m}^{\K}}\gz{(1-t)D_{2}}\dint t\\
&= 
\int\limits_{0}^{1}\hskip-5pt\int\limits_{\btop{D_{1}\in\MK{n},}{D_{2}\in\MK{m}}}
\hskip-10pt
\gz{t^{n}\det D_{1}}^{\alpha+\frac{md}{2}}\gz{(1-t)^{m}\det D_{2}}^{\alpha+\frac{nd}{2}}
  \mu(n,m,\alpha)\\
&\hskip5cm  t^{\mc{D}_{n}^{\K}}(1-t)^{\mc{D}_{m}^{\K}}
  \dint\la_{\mc{D}_{n}^{\K}}\gz{D_{1}}
  \dint\la_{\mc{D}_{m}^{\K}}\gz{D_{2}}\dint t.
\end{align*}
Performing the integration with respect to $D_{1}$ yields
\begin{equation*}
\int\limits_{D_{1}\in\MK{n}}\hskip-10pt 
  \gz{\det D_{1}}^{\alpha+\frac{md}{2}}\dint\la_{\mc{D}_{n}^{\K}}\gz{D_{1}} 
=W\gz{\MK{n},{\det}^{\alpha+\frac{md}{2}}}.
\end{equation*}
Similarly, integrating with respect to $D_{2}$ gives
$\di W\gz{\MK{m},{\det}^{\alpha+\frac{nd}{2}}}$.
Notice that the integral with respect to $t$ is just the beta function itself. 
Thus, the integral of the function ${\det}^{\alpha}$ on $\MK{n + m}$ 
  can be expressed as
\begin{align*}
W\gz{\MK{n+m},{\det}^{\alpha}}=
  W&\gz{\MK{n},{\det}^{\alpha+\frac{md}{2}}}W\gz{\MK{m},{\det}^{\alpha+\frac{nd}{2}}}
  \mu(n,m,\alpha)\\
&\times
  \B\gz{n\alpha+\frac{nmd}{2}+\mc{D}_{n}^{\K}+1,m\alpha+\frac{nmd}{2}+\mc{D}_{m}^{\K}+1}
\end{align*}

Since Theorem~\ref{theor_previousdetintegral} provides us the values of $W$ function, 
  we reach the following statement.

\begin{theorem}
Consider the matrix space $\K^{n\times m}$ and a parameter $\alpha\in\Rpn$.
Then we have the following equality.
\begin{equation}
\hskip-10pt\int\limits_{C\in\B_{1}\gz{\K^{m\times n}}}
  \hskip-20pt{\det}^{\alpha}\gz{1-C^{*}C} \dint\la_{dnm}(C)
=\pi^{\frac{nmd}{2}}\times\prod_{i=0}^{m-1}\frac{\Gamma\gz{\frac{di}{2}+\alpha+1}}
                    {\Gamma\gz{\frac{d(n+i)}{2}+\alpha+1}}
\end{equation}
\end{theorem}

Since the integral in the previous Theorem was defined as $\mu(n,m,\alpha)$, we have
\begin{equation}
\mu(n,m,\alpha)
=\pi^{\frac{nmd}{2}}\times\prod_{i=0}^{m-1}\frac{\Gamma\gz{\frac{di}{2}+\alpha+1}}
                    {\Gamma\gz{\frac{d(n+i)}{2}+\alpha+1}}.
\end{equation}

It is worth noting the special case $\alpha=0$ in a separate theorem.

\begin{theorem}
The volume of the unit ball in the operator norm for the matrix space $\K^{n\times m}$ 
  is
\begin{equation*}
V\gz{\B_{1}\gz{\K^{n\times m}}} = \pi^{\frac{nmd}{2}}\prod_{i = 0}^{m - 1}
  \frac{\Ga\gz{\frac{id}{2} + 1}}{\Ga\gz{\frac{\gz{n + i}d}{2} + 1}}.
\end{equation*}
\end{theorem}

\subsection{State Spaces Composed of Constrained Matrix Spaces}

We can now derive an analogous formula for the case in which the diagonal blocks 
  $D_{1}$ and $D_{2}$ belong to constrained state spaces. 
Repeating the above calculation, we obtain the following result.

\begin{theorem}
\label{theor_sumofstatespaceswithCmatrix}
For state spaces $\MK{n}\gz{\mf{I}_{1}}$ and $\MK{m}\gz{\mf{I}_{2}}$, let us define
\begin{align*}
&\MK{n + m}\gz{\mf{I}_{1}\boxplus \mf{I}_{2}}\\
&\coloneq
\kz{\begin{pmatrix} tD_{1} & C \\ C^{\ast} & (1-t)D_{2} \end{pmatrix}\in\MK{n + m}
\setvert{t\in\left]0,1\right[, 
  D_{1}\in \MK{n}\gz{\mf{I}_{1}}, D_{2}\in \MK{m}\gz{\mf{I}_{2}}}}.
\end{align*}
The integral of the function ${\det}^\alpha$, where $\alpha\in\Rpn$, 
  over the state space defined above is 
\begin{align*}
W&\gz{\MK{n + m}\gz{\mf{I}_{1}\boxplus\mf{I}_{2}},{\det}^{\alpha}} 
 =W\gz{\MK{n}\gz{\mf{I}_{1}},{\det}^{\alpha+\frac{md}{2}}}
  W\gz{\MK{n}\gz{\mf{I}_{2}},{\det}^{\alpha+\frac{nd}{2}}}\\
&\hskip2cm\times\mu(n,m,\alpha)\times
  \B\gz{\frac{nmd}{2} + \mc{D}_{n}^{\K}\gz{\mf{I}_{1}}+1, 
  \frac{nmd}{2} + \mc{D}_{m}^{\K}\gz{\mf{I}_{2}}+1}.
\end{align*}
\end{theorem}

This formula is particularly useful because it possibly allows us to determine the volumes 
  of state spaces beyond the class of those that are simply computable 
  by row integration, as defined above. 

The central idea behind the preceding volume computation is an appropriate 
  decomposition of the state space, which is worth stating separately as a theorem.

\begin{theorem}
For state spaces $\MK{n}\gz{\mf{I}_{1}}$ and $\MK{m}\gz{\mf{I}_{2}}$ the map
\begin{align*}
\varphi:&\MK{n}\gz{\mf{I}_{1}}\times\MK{m}\gz{\mf{I}_{2}}
  \times\B_{1}\gz{\K^{n\times m}}\times\Delta_{1}\to
  \MK{n+ m}\gz{\mf{I}_{1}\boxplus\mf{I}_{2}}\\
&(D_{1},D_{2},X,t)\mapsto 
  \begin{pmatrix} tD_{1} & \sqrt{t(1-t)}D_{1}^{1/2}XD_{2}^{1/2} \\ 
  \sqrt{t(1-t)}D_{2}^{1/2}X^{\ast}D_{1}^{1/2} & (1-t)D_{2} \end{pmatrix}
\end{align*}
establishes a smooth map between the open sets.
\end{theorem}
\begin{proof}
The proof follows the same approach as that of Lemma~\ref{block_vol_decomp},
  with the equivalences in Equation~\eqref{eq:equivalencesinblocklemma} 
  playing a key role.
\end{proof}

\begin{theorem}
\label{theor_sumofstatespaceswithzeros}
A simpler composite object can be constructed from the state spaces
  $\MK{n}\gz{\mf{I}_{1}}$ and $\MK{m}\gz{\mf{I}_{2}}$, which can be defined as
\begin{align*}
&\MK{n + m}\gz{\mf{I}_{1}\oplus \mf{I}_{2}}\\
&\coloneq
\kz{\begin{pmatrix} tD_{1} & 0 \\ 0 & (1-t)D_{2} \end{pmatrix}\in\MK{n + m}
\setvert{t\in\left]0,1\right[, D_{1}\in \MK{n}\gz{\mf{I}_{1}},
  D_{2}\in \MK{m}\gz{\mf{I}_{2}}}}.
\end{align*}
The integral of the function ${\det}^\alpha$, where
  $\alpha\in\Rpn$, on the state space defined above is
\begin{align*}
&W\gz{\MK{n + m}\gz{\mf{I}_{1}\oplus\mf{I}_{2}},{\det}^{\alpha}}\\  
&\hskip4mm=W\gz{\MK{n}\gz{\mf{I}_{1}},{\det}^{\alpha}}
  W\gz{\MK{m}\gz{\mf{I}_{2}},{\det}^{\alpha}}
  \B\gz{n\alpha+\mc{D}_{n}^{\K}+1,m\alpha+\mc{D}_{m}^{\K}+1}.
\end{align*}
\end{theorem}
\begin{proof}
The following simple computation proves the Theorem.
\begin{align*}
&\int\limits_{0}^{1}\hskip-5pt\int\limits_{\btop{D_{1}\in\MK{n},}{D_{2}\in\MK{m}}}
  {\det}^{\alpha}\begin{pmatrix} tD_{1} & 0 \\ 0 & (1-t)D_{2} \end{pmatrix}
  \dint\la_{\mc{D}_{n}^{\K}}\gz{tD_{1}}
  \dint\la_{\mc{D}_{m}^{\K}}\gz{(1-t)D_{2}}\dint t\\
&= 
\int\limits_{0}^{1}\hskip-5pt\int\limits_{\btop{D_{1}\in\MK{n},}{D_{2}\in\MK{m}}}
\hskip-10pt
\gz{t^{n}\det D_{1}}^{\alpha}\gz{(1-t)^{m}\det D_{2}}^{\alpha}
  t^{\mc{D}_{n}^{\K}}(1-t)^{\mc{D}_{m}^{\K}}\\
&\hskip5cm 
  \dint\la_{\mc{D}_{n}^{\K}}\gz{D_{1}}
  \dint\la_{\mc{D}_{m}^{\K}}\gz{D_{2}}\dint t\\
&=W\gz{\MK{n}\gz{\mf{I}_{1}},{\det}^{\alpha}}
  W\gz{\MK{m}\gz{\mf{I}_{2}},{\det}^{\alpha}}
  \B\gz{n\alpha+\mc{D}_{n}^{\K}+1,m\alpha+\mc{D}_{m}^{\K}+1}
\end{align*}
\end{proof}

The previous construction can be generalized to an important and physically relevant
  scenario that occurs frequently in applications and was mentioned in the introduction.

\begin{theorem}
\label{theor_volumeofcommutant}
Assume that $C\in\K^{n\times n}$ is a self-adjoint operator
  with pairwise distinct eigenvalues $\la_{1},\la_{2},\ldots,\la_{k}$ with
  multiplicity $r_{1},r_{2},\ldots,r_{k}$ (so $\di \sum_{i=1}^{k}r_{i}=n$), 
  and consider the following set of states.
\begin{equation*}
\MK{n}(\sz{C,\cdot}=0)\coloneq\kz{D\in\MK{n}\setvert{\sz{C,D}=0}}
\end{equation*}
We have the following for the integral of the function ${\det}^\alpha$, 
  where $\alpha\in\Rpn$, over the state space defined above
\begin{equation*}
\int\limits_{\MK{n}(\sz{C,\cdot}=0)}\hskip-15pt{\det}^{\alpha}\dint\la_{\mc{D}_{n}^{\K}}
  =\frac{\di\prod_{i=1}^{k} W\gz{\MK{r_{i}},{\det}^{\alpha}}
          \Ga\gz{r_{i}\alpha+\mc{D}_{r_{i}}^{\K}+1)}}
        {\Ga\gz{n\alpha+\mc{D}_{r_{1}}^{\K}+\mc{D}_{r_{2}}^{\K}+\ldots
          +\mc{D}_{r_{k}}^{\K}+n}},
\end{equation*}
where $\di \mc{D}_{m}^{\K}=\frac{(m-1)(md+2)}{2}$.
\end{theorem}
\begin{proof}
Let us introduce the notation 
\begin{equation*}
\widetilde{C}=\Diag\bigr(\underbrace{\la_{1},\la_{1},\ldots,\la_{1}}_{r_{1}},
\underbrace{\la_{2},\la_{2},\ldots,\la_{2}}_{r_{2}},\ldots,
\underbrace{\la_{k},\la_{k},\ldots,\la_{k}}_{r_{k}}\bigr),
\end{equation*}
and diagonalize $C$ as $C=U\widetilde{C}U^{*}$.
Then we have $D\in\MK{n}(\sz{C,\cdot}=0)$ if and only if 
  $U^{*}DU\in \MK{n}\gz{\sz{\widetilde{C},\cdot}=0}$.
Because of the unitary invariance of the volume measure, changing the variable
  to $\widetilde{D}=U^{*}DU$ gives us
\begin{equation*}
\int\limits_{\MK{n}(\sz{C,\cdot}=0)}\hskip-15pt
  \gz{\det D}^{\alpha}\dint\la_{\mc{D}_{n}^{\K}}(D)=
\int\limits_{\MK{n}\gz{\sz{\widetilde{C},\cdot}=0}}\hskip-15pt
  \gz{\det\widetilde{D}}^{\alpha}\dint\la_{\mc{D}_{n}^{\K}}(\widetilde{D}).
\end{equation*}
Moreover, we have
\begin{equation*}
\MK{n}\gz{\sz{\widetilde{C},\cdot}=0}=\gz{\bigoplus_{i=1}^{k}\K^{r_{i}\times r_{i}}}
 \cap \MK{n}. 
\end{equation*}
This yields the same structure for $k$ direct summands as that obtained for two
  direct summands in the proof of Theorem~\ref{theor_sumofstatespaceswithzeros}.
In this case the multivariate beta function was expressed by gamma functions in the
  theorem.
\end{proof}

\subsection{Computable spaces}

So far, we have computed the volume and the expected value of the determinant function
  via integrating with respect to the last column.
The exact same procedure can be done by integrating with respect to the first 
  row.
Moreover, these methods can be combined, and the preceding theorems can be applied
  successively to evaluate the volume. 
These observations motivate the following definition.

\begin{definition}
The state space $\MK{n}\gz{\mf{I}}$ is said to be 
  \emph{simply volume-computable}, 
  or, for short, \emph{simply computable}, if its volume can be evaluated by successively 
  applying the following four reduction rules. 
Each application of a rule reduces the size of the matrix by $1$. 
A state space is called computable if this procedure terminates in a matrix space 
  whose volume is explicitly known.
\begin{enumerate}
\item If the first $k$ entries in the last column above the diagonal are constrained 
  to be zero, for some $k\in\N$, then one can integrate over the remaining non-zero 
  entries in that column.
\item If the first $k$ entries in the first row above the diagonal are constrained 
  to be zero, for some $k\in\N$, then one can integrate over the remaining non-zero 
  entries in that row.
\item Let $I_n$ denote the set of indices corresponding to the zero entries 
  in the last column. 
If $\di\det A^{\gz{I_n}}=\prod_{i\in I_n}a_i$ holds, then one can integrate over 
  the remaining non-zero entries in the last column above the diagonal.
\item Let $J_1$ denote the set of indices corresponding to the zero entries 
  in the first row. 
If $\di\det A^{\gz{J_1}}=\prod_{i\in J_1}a_i$ holds, then one can integrate over 
  the remaining non-zero entries in the first row above the diagonal.
\end{enumerate}
\end{definition}

Theorems~\ref{theor_sumofstatespaceswithCmatrix} and \ref{theor_sumofstatespaceswithzeros}
  motivate the following definition.

\begin{definition}
The state space $\MK{n}\gz{\mf{I}}$ is said to be 
  \emph{decomposition volume-computable}, 
  or, for short, \emph{decomposition-computable}, 
  if it is simply computable or
  admits a finite sequence of decompositions of the
  form given in Theorem \ref{theor_sumofstatespaceswithCmatrix} and 
  \ref{theor_sumofstatespaceswithzeros}, such that all resulting component state spaces
  are simply computable.
\end{definition}

It is important to emphasize that we do not claim that only the volume 
  of decomposition-computable state spaces can be evaluated. 
In fact, in Subsection~\ref{subs:5cycle}, we present an explicit volume computation 
  for a state space that is not decomposition-computable.

\section{Graph Representation}
\subsection{Notations and Theorems in the Language of Graphs}

Consider a general $n\times n$ quantum state space. 
Since there are $\frac{n(n-1)}{2}$ off-diagonal entries, each of which 
  can independently be set to zero, there are $\di 2^{n(n-1)/2}$ possible constrained
  state spaces. 
However, the Euclidean volume considered here is unitarily invariant and, 
  in particular, invariant under simultaneous permutations of the rows and columns 
  of the matrices. 
This invariance motivates the representation of state spaces with constraints
  in terms of graphs.

To each state space $\MK{n}\gz{\mf{I}}$, where
  $\mf{I}=\gz{I_{2},I_{3},\ldots,I_{n}}$ determines the zero places, 
  we associate an undirected labelled graph 
  with $n$ vertices, in which vertices $i$ and $j$ are connected if and only if 
  $i\in I_j$ or $j\in I_i$. 
Because of the unitary invariance of the volume, 
  relabelling the vertices does not change the volume associated with the graph. 
Thus, the volume depends only on the underlying graph structure, 
  rather than on the particular labelling of its vertices. 
Consequently, instead of considering $2^{n(n-1)/2}$ possible constrained state spaces, 
  it suffices to consider the isomorphism classes of undirected graphs on $n$ vertices,
  that is, the unlabelled undirected graphs.

As an example, consider the state space $\MR{4,\text{ex}}$ given by states of the form
  as in Equation~\eqref{eq:examplestatespace}.
The graph corresponding to this state space is the following.

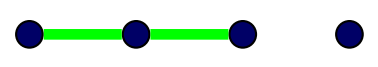
\begin{figure}[H]
\begin{center}
\begin{tikzpicture}[scale=0.2]
\node (1) at (20.0bp,18.0bp) [n] {};
\node (2) at (120.0bp,18.0bp) [n] {};
\node (3) at (220.0bp,18.0bp) [n] {};
\node (4) at (320.0bp,18.0bp) [n] {};
\draw [line width=2pt,draw=green] (1)--(2);
\draw [line width=2pt,draw=green] (2)--(3);
\end{tikzpicture}
\end{center}
\caption{The graph representation of the state space $\MR{4,\text{ex}}$.}
\end{figure}

It is natural to ask which graphs represent constrained simply computable state spaces. 
To address this question, we first introduce the notion of simple computability for 
  graphs.

\begin{definition}
We say that an unlabelled undirected graph $\mf{g}$ with $n$ vertices 
  is \emph{simply volume-computable}, or for short, \emph{simply computable}
  if there exists a labelling of its vertices 
  such that the corresponding labelled graph represents a simply computable state space.
We call an unlabelled undirected graph $\mf{g}$ with $n$ vertices 
  \emph{decomposition volume-computable}, or for short, \emph{decomposition-computable}
  if there exists a labelling of its vertices 
  such that the corresponding labelled graph represents a 
  decomposition-computable state space.
\end{definition}

If $P$ is a vertex of a graph $\mf{g}$, the \emph{neighbourhood of $P$} is the set 
  of all vertices adjacent to $P$.
A subset of vertices $\mf{h}\subseteq\mf{g}$ is called a \emph{clique} if 
  every pair of distinct vertices in $\mf{h}$ is adjacent.

It follows directly from the definition that a graph $\mf{g}$ is simply computable 
  if and only if its vertices can be numbered in such a way that repeated 
  application of the following reduction steps, in any order, reduces the 
  graph to a single vertex.
\begin{enumerate}
\item If the last vertex is adjacent to vertices $1,2,\ldots,k$, for some $k\in\N$, 
  then the last vertex and all its incident edges can be removed.
\item If the first vertex is adjacent to vertices $2,3,\ldots,k$, for some $k\in\N$, 
  then the first vertex and all its incident edges can be removed.
\item If the neighbourhood of the last vertex is a clique, then the last vertex 
  and all its incident edges can be removed.
\item If the neighbourhood of the first vertex is a clique, then the first vertex 
  and all its incident edges can be removed.
\end{enumerate}

The \emph{disjoint union} of two graphs is just the copy of the two graphs with their
  inner nodes.
The \emph{graph join} of two graphs is the copy of the two graphs with their
  inner nodes and additional edges connecting each vertex in one of the initial graphs 
  to all vertices of the other.

It follows directly from the definition that every simply computable graph is 
  decomposition-computable. 
Moreover, by Theorems~\ref{theor_sumofstatespaceswithCmatrix}
  and~\ref{theor_sumofstatespaceswithzeros}, 
  the graph join and the disjoint union of two decomposition-computable graphs 
  are again decomposition-computable.

Using simple programming tools, we were able to investigate the abundance of simply 
  computable cases through brute force methods, meaning that we have checked every 
  possible labelling of the vertices. 
However, due to the computational complexity of the task, we were only able to check 
  simply-computableness for state spaces represented by graphs with no more than $7$ 
  vertices. 
Our findings are recorded in Table~\ref{table_numberofgraphs}.

\begin{table}[ht]
\label{table_numberofgraphs}
\begin{center}
\begin{tabular}{|c|c|c|c|}
\hline
Vertices	& All graphs  & Not simply computable & Ratio \\ \hline
2 &    2 &   0 &  0     \\ \hline
3 &    4 &   0 &  0     \\ \hline
4 &   11 &   0 &  0     \\ \hline
5 &   34 &   1 &  2.9\% \\ \hline
6 &  156 &  10 &  6.4\% \\ \hline
7 & 1044 & 158 & 15.1\% \\ \hline
\end{tabular}
\end{center}
\caption{The table shows the total number of graphs and the number of graphs 
  that are not simply volume-computable for a small number of vertices.}
\end{table}

Most notably, all instances of constrained state spaces are simply computable 
  up to size $4$ (we list the corresponding volume values up to size $5$ in the form 
  of a table in the Appendix).  
However, much to our displeasure, the number of not simply computable cases becomes 
  abundant quickly with the increase of size. 
This becomes most apparent by looking at the ratio of the number of 
  not simply computable graphs to the number of all graphs. 
In the $5\times 5$ case, there is exactly one constrained state space that is neither
  simply computable or decomposition-computable, and whose graph representation is the
  5-cycle. 
This case is of special importance and we will further discuss it in 
  Section~\ref{subs:5cycle} since the volume of the corresponding off-diagonal space
  $\NK{5}\gz{\pentagon}$ can still be calculated despite not fitting either of our 
  categories. 
In the 6-vertex case, Table~\ref{table_notdecompositioncomputables6} shows
  the not decomposition-computable graphs.

\begin{table}
\label{table_notdecompositioncomputables6}
\begin{center}
\begin{tabular}{|c|c|c|c|c|}
\hline
$\pentagoncenter$ & $\pentagoni$ & $\pentagonii$ & $\pentagonini$ & $\pentagoniii$ \\[1em]
\hline
$\pentagoniini$ & $\pentagoniiii$ & $\pentagoniiiii$ & $\reghexagon$ & $\hexagonduobletriangle$ \\[1em]
\hline
\end{tabular}
\end{center}
\caption{The not decomposition-computable graphs with 6 vertices.}
\end{table}

Many of these can obviously be reduced to the previously mentioned 5-cycle; hence, the volume can be calculated despite the lack of decomposition-computableness. 
The 6-cycle and its offspring, however, pose a greater challenge. 
It can be generally stated that the $n$-cycle for $n \geq 5$ represents a constrained 
  state space that is not decomposition-computable. Knowing this, it is not surprising that the number of not simply computable cases increases rapidly with the number of vertices.

Our most remarkable result is that, up to 7 vertices, a graph $\mf{g}$ being simply computable is equivalent to its graph complement $\mf{g}^{\ast}$ being simply computable. Conversely, a graph $\mf{g}$ is not decomposition-computable if and only if its graph complement $\mf{g}^{\ast}$ is not decomposition-computable. Based on our findings, we state the following conjecture for the general case.

\begin{conjecture}\label{conj:closedcomplement}
    Let $\mf{g}$ be a graph representing a constrained state space. Then $\mf{g}$ is simply computable if and only if its graph complement $\mf{g}^{\ast}$ is simply computable. Furthermore, $\mf{g}$ is not decomposition-computable if and only if neither is its graph complement $\mf{g}^{\ast}$. 
\end{conjecture}

We briefly mention that the first statement of the conjecture is stronger since it implies, although not directly, the second one. The converse is not true. We will see this in a short while.

Now, let us define the sets of graphs

\begin{align*}
    \mc{A} &\coloneq \kz{\mf{g}\left|\mf{g}\ \text{is decomposition-computable}\right.},\\
    \mc{B} &\coloneq \kz{\mf{g}\left|\mf{g}\ \text{is simply computable}\right.},\\
    \mc{C} &\coloneq \kz{\mf{g}\left|\mf{g}\ \text{is row-column computable}\right.},
\end{align*}

and let $\mc{G}$ be the set of all graphs representing constrained state spaces. By row-column computable, we mean that the graph can be reduced to a single vertex using only steps 1 and 2. The importance of this will be discussed soon. It is then trivial that
\begin{equation}\label{eq:graphsets}
    \mc{C}\subseteq\mc{B}\subseteq\mc{A}\subseteq\mc{G}.
\end{equation}
The above conjecture states nothing else but that the sets $\mc{B}$ and $\mc{G}\setminus\mc{A}$ are closed under the graph complement operation. We have confirmed this to be true for up to $7$ vertices.

Another natural question to pose is whether any of the containments in Equation~\eqref{eq:graphsets} is in fact an equality.

Up to $7$ vertices, we have observed that decomposition-computableness provides a sufficient condition for simply-computableness; thus, $\mc{B} = \mc{A}$ if we only consider graphs with no more than $7$ vertices. Note that if Conjecture~\ref{conj:closedcomplement} holds, then the general containment promptly follows. To see this, notice that by definition, a graph $\mf{g}$ is decomposition-computable if and only if it can be obtained either as the disjoint union of simply computable graphs or as a graph join of decomposition-computable graphs. In the former case, the graph $\mf{g}$ itself is trivially simply computable. The latter, by recursion, implies that the elementary graphs forming the graph join are simply computable. But then, the graph complement $\mf{g}^{\ast}$ is a disjoint union of simply computable graphs, which implies the property for $\mf{g}$ as well.

Although at first glance, Conjecture~\ref{conj:closedcomplement} being true might hinder the importance of defining the decomposition-computable property in the first place, our method of using block matrices for volume calculations is useful from the viewpoint of computational complexity, as it greatly simplifies calculations in cases where the elementary graphs and their corresponding volumes are known. Furthermore, the decomposition-computable property, or its absence, can be easier to detect than simply-computableness.

Lastly, we have investigated whether all of our reduction steps are required to confirm simply-computableness. 
It is trivial that omitting reduction steps 1 and 2 would yield a smaller number 
  of simply computable cases compared to their additional involvement. 
For our preliminary results stated in Theorem~\ref{theor_simpcompvol}, 
  we used the notion of simply-computableness by row integration, which essentially
  corresponds to the reduction process defined by steps 1 and 3 
  (or alternatively, steps 2 and 4). 
This reduction also misses some cases that would otherwise be simply computable, most 
  notably the following graph.

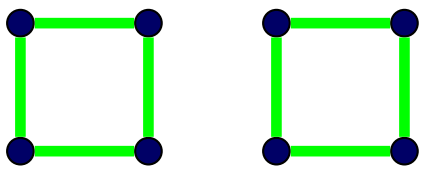
\begin{figure}[H]
\begin{center}
\begin{tikzpicture}[scale=0.4]
\node (1) at (0.0bp,0.0bp) [n] {};
  \node (2) at (0.0bp,60.0bp) [n] {};
  \node (3) at (60.0bp,0.0bp) [n] {};
  \node (4) at (60.0bp,60.0bp) [n] {};
  \node (5) at (120.0bp,0.0bp) [n] {};
  \node (6) at (120.0bp,60.0bp) [n] {};
  \node (7) at (180.0bp,0.0bp) [n] {};
  \node (8) at (180.0bp,60.0bp) [n] {};
  \draw [line width=2pt,draw=green] (1)--(2);
  \draw [line width=2pt,draw=green] (1)--(3);
  \draw [line width=2pt,draw=green] (3)--(4);
  \draw [line width=2pt,draw=green] (2)--(4);
  \draw [line width=2pt,draw=green] (5)--(6);
  \draw [line width=2pt,draw=green] (5)--(7);
  \draw [line width=2pt,draw=green] (7)--(8);
  \draw [line width=2pt,draw=green] (6)--(8);
\end{tikzpicture}
\end{center}
\caption{Example simply computable graph that is missed by solely using reduction steps 1 and 3.}
\end{figure}
  
We previously posed the question of whether the first containment in Equation~\eqref{eq:graphsets} is an equality. This would correspond to omitting steps 3 and 4 from the reduction process.
  Up to $7$ vertices, we have confirmed that steps 3 and 4 are redundant, as their usage does not increase the number of 
  simply computable graphs; thus, $\mc{C} = \mc{B}$ for graphs with no more than $7$ vertices. However, this need not be the case 
  in general. 
The question remains whether the last two steps in the reduction process produce additional simply computable 
  cases for graphs with a higher number of vertices.

\subsection{5-cycle}\label{subs:5cycle}

Consider the off-diagonal space $\NK{5}(\pentagon)$ which consists of positive definite matrices of the form
\begin{equation*}
A=\begin{pmatrix}
1 & x & 0 & z & 0\\
\bar{x} & 1 & y & 0 & 0\\
0 & \bar{y} & 1 & 0 & u\\
\bar{z} & 0 & 0 & 1 & v\\ 
0 & 0 & \bar{u} & \bar{v} & 1\end{pmatrix},
\end{equation*}
  where the elements are from the field $\K$.
The graph representation of this state is as follows.

\begin{figure}[H]
\begin{center}
\begin{tikzpicture}[scale=0.2]
\node (1) at (139.1bp,18.0bp) [n] {};
  \node (5) at (27.0bp,54.424bp) [n] {};
  \node (3) at (208.39bp,113.36bp) [n] {};
  \node (2) at (27.0bp,172.3bp) [n] {};
  \node (4) at (139.1bp,208.72bp) [n] {};
  \draw [line width=2pt,draw=green] (1)--(3);
  \draw [line width=2pt,draw=green] (1)--(5);
  \draw [line width=2pt,draw=green] (2)--(5);
  \draw [line width=2pt,draw=green] (2)--(4);
  \draw [line width=2pt,draw=green] (4)--(3);
\end{tikzpicture}
\end{center}
\caption{The graph representation of the state space $\NK{5}(\pentagon)$.}
\end{figure}
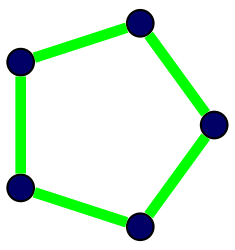

To evaluate the volume of this state space, first we consider the upper-left $4\times 4$
  submatrix ($A_{4}$) to be fixed and we integrate with respect to the last
  column.
We have for the determinant
\begin{equation*}
\det A=\det A_{4}-\scal{\begin{pmatrix} u\\ v\end{pmatrix}, 
  T_{4,34} \begin{pmatrix} u\\ v\end{pmatrix}},
\end{equation*}
  where $\det T_{4,34}=\det A_{2}\times\det A_{4}$.
It means, that the volume in variables $u$ and $v$ is
\begin{equation*}
V(A_{4})=\int\limits_{\det A>0} 1 \dint\la_{2d}(u,v)
  =(\det A_{2})^{-d/2}(\det A_{4})^{d/2}\times H_{2d,0}.
\end{equation*}
The inequality $0<\det A_{4}$ can be reformulated in terms of $z$ as
\begin{equation*}
\abs{z}<\sqrt{\frac{\det A_{3}}{1-\abs{y}^2}},
\end{equation*}
therefore, the volume for the fixed matrix $A_{3}$ is
\begin{align*}
V&(A_{3})=
\int\limits_{\abs{z}<\sqrt{\frac{\det A_{3}}{1-\abs{y}^2}}}
(\det A_{2})^{-d/2}(\det A_{4})^{d/2}H_{2d,0}\dint\la_{d}(z)\\
&=H_{2d,0}(\det A_{2})^{-d/2}
  \times\int\limits_{\abs{z}<\sqrt{\frac{\det A_{3}}{1-\abs{y}^2}}}
  \gz{\det A_{3}-\abs{z}^{2}(1-\abs{y}^2)}^{d/2}\dint\la_{d}(z)\\
&=H_{2d,0}H_{d,d/2}\frac{\gz{\det A_{2}}^{-d/2}\times\gz{\det A_{3}}^{d}}
  {\gz{1-\abs{y}^{2}}^{d/2}}\\
&=H_{2d,0}H_{d,d/2}\frac{\gz{1-\abs{x}^{2}-\abs{y}^{2}}^{d}}
  {\gz{1-\abs{x}^{2}}^{d/2}\gz{1-\abs{y}^{2}}^{d/2}}.
\end{align*}
If $\K=\R$, then we have for the volume
\begin{align*}
V_{\R}&=H_{2,0}H_{1,1/2}\int_{\btop{x,y\in\R}{x^{2}+y^{2}<1}}\frac{1-x^{2}-y^{2}}
  {\sqrt{1-x^{2}}\times\sqrt{1-y^{2}}}\dint (x,y)\\
&=2\pi^{2}\int_{0}^{1}\int_{0}^{\sqrt{1-x^{2}}}\frac{1-x^{2}-y^{2}}
  {\sqrt{1-x^{2}}\times\sqrt{1-y^{2}}}\dint y\dint x\\
&=2\pi^{2}\int_{0}^{1}\frac{1-2x^{2}}{2\sqrt{1-x^2}}\arcsin\sqrt{1-x^{2}}+\frac{x}{2}
  \dint x,
\end{align*}
  where we may apply the elementary substitution $x = \cos{t}$.
\begin{equation*}
V_{\R}=\pi^{2}\int_{0}^{\frac{\pi}{2}}(1-2\cos^{2}(t))t+\sin(t)\cos(t)\dint t=\pi^2
\end{equation*}
If $\K=\C$, then after changing to polar coordinates in
  both variables, for the volume, we have a less obvious integral
\begin{align*}
V_{\C}&=H_{4,0}H_{2,1}\int_{\btop{x,y\in\R^{2}}{\norm{x}^{2}+\norm{y}^{2}<1}}
  \frac{\gz{1-\norm{x}^{2}-\norm{y}^{2}}^{2}}
  {\gz{1-\norm{x}^{2}}\times\gz{1-\norm{y}^{2}}}\dint (x,y)\\
&=\frac{\pi^{3}}{4}\int\limits_{0}^{1}\int\limits_{0}^{\sqrt{1-R^{2}}}
  4\pi^{2} \frac{\gz{1-R^{2}-r^{2}}^{2}}
  {\gz{1-R^{2}}\times\gz{1-r^{2}}}\times rR\dint r\dint R\\
&=\frac{\pi^{5}}{4}\int\limits_{0}^{1} \frac{1-4R^{2}+R^{4}(3-4\ln R)}{1-R^{2}}\times R
  \dint R=\frac{\pi^{5}}{24}\gz{\pi^2-9}.
\end{align*}
Finally, if $\K=\Hq$, then the volume integral is
\begin{align*}
V_{\Hq}&=H_{8,0}H_{4,2}\int_{\btop{x,y\in\R^{4}}{\norm{x}^{2}+\norm{y}^{2}<1}}
  \frac{\gz{1-\norm{x}^{2}-\norm{y}^{2}}^{4}}
  {\gz{1-\norm{x}^{2}}^{2}\times\gz{1-\norm{y}^{2}}^{2}}\dint (x,y)\\
&=\frac{\pi^{6}}{288}\int\limits_{0}^{1}\int\limits_{0}^{\sqrt{1-R^{2}}}
  4\pi^{4} \frac{\gz{1-R^{2}-r^{2}}^{4}}
  {\gz{1-R^{2}}^{2}\times\gz{1-r^{2}}^{2}}\times r^{3}R^{3}\dint r\dint R\\
&=\frac{\pi^{10}}{72}\int\limits_{0}^{1} 
  \frac{R^{8}(24\ln R-37)+8R^{6}(1+12\ln R)+36R^{4}-8R^{2}+1}{24\gz{1-R^{2}}^{2}}
  \times R^{3} \dint R\\
&=\frac{\pi^{10}}{72}\times\frac{1}{96}\gz{84\pi^{2}-829}.
\end{align*}

\newpage

\section{Concluding Remarks}

We investigated the volume of finite-dimensional quantum mechanical state spaces 
  subject to constraints that require certain entries of the density matrices to vanish, 
  over the fields $\R$, $\C$, and $\Hq$.
We presented methods and theorems that allow us to compute these volumes explicitly 
  for a specific set of constraints. 
We also showed that, for a general set of constraints, these methods lead to rather complicated 
  integral formulas.
Constrained state spaces can be represented by graphs in a natural way, which enabled us to 
  introduce and study several classes of graphs via computer simulations that led us to formulate various conjectures concerning these 
  graph classes.

Several new research directions emerged during the development of the ideas presented 
  in this paper.
From a graph-theoretic perspective, it would be interesting to investigate 
  whether a more natural characterization can be given for the presented graph classes, and to clarify the relationship between 
  them.
As mentioned above and illustrated in a separate subsection, there are constraints 
  for which the corresponding volume can be computed, although it is not yet clear 
  how to characterize precisely the class of all such constraints. 
Identifying these constraints and finding a general characterization of them constitutes another interesting direction for future research.
Finally, we hope that the methods presented here may also prove useful in 
  computing the volumes of other matrix spaces subject to additional constraints.

\section*{AI Usage Disclosure}
Generative AI tools were used solely for grammar checking. 
No AI systems generated mathematical statements, proofs, counterexamples, 
  or computations.

\section*{Appendix}

Here, we present tables summarizing the volumes of several constrained matrix spaces. 
In particular, we consider off-diagonal matrix spaces over the real and complex fields 
  for matrices of sizes $2\times2$, $3\times3$, $4\times 4$, and $5\times 5$.
\medskip

The columns of the tables are organized as follows.
\smallskip

\noindent
First column: The matrix constraints are illustrated schematically. 
The diagonal entries are fixed to $1$, while the off-diagonal entries are denoted by 
  $0$ if they are constrained to vanish and 
  by $\cdot$ if they are free parameters subject to the positivity constraint.
\smallskip

\noindent
Second column: The graph representation corresponding to the given constraint 
  is given.
\smallskip

\noindent
Third and sixth columns: The volumes of the corresponding off-diagonal matrix spaces 
  are presented $V^{\C}_{\mc{N}}$ for the complex and 
  $V^{\R}_{\mc{N}}$ for the real cases, respectively.
\smallskip

\noindent
Fourth and seventh columns: The volumes are normalized by the volume of the unit ball 
  in the corresponding dimension. 
Thus, these columns show the ratio between the volume of the constrained off-diagonal
  matrix space and that of the corresponding unit ball.
\smallskip

\noindent
Fifth and eighth columns: The corresponding diagonal factors, 
  which was introduced in Lemma~\ref{lemma_offdiagonaltimesdiagonal} 
  and defined by Equation~\eqref{eq:deltafactor},
  are given for the respective state spaces.
\medskip

From the table the volume of the state space can be computed as
\begin{equation*}
V^{\K}(\mc{M})=V^{\K}_{\mc{N}}\times\delta^{\K}_{\mc{N}}
\end{equation*}
  and the Hilbert--Schmidt volume of the space is as
\begin{equation*}
V^{\K}_{\HS}(\mc{M})=V^{\K}(\mc{M})\times\sqrt{n}\times 2^{p\times d/2},
\end{equation*}
  where $n$ denotes the matrix size, $p$ is the number of dots (free entries) 
  in the matrix representation, and $d$ is the dimension of the field $\K$ over $\R$.

\medskip

\noindent
$2\times 2$ matrices:

\begin{longtable}[H]{    | >{$}w{c}{20mm}<{$} | >{$}w{c}{20mm}<{$} |
       >{$}w{c}{5mm}<{$} | >{$}w{c}{5mm}<{$}  | >{$}w{c}{5mm}<{$}  |
       >{$}w{c}{5mm}<{$} | >{$}w{c}{5mm}<{$}  | >{$}w{c}{10mm}<{$} |}
\hline
\text{Matrix} & \text{Graph} 
  & V^{\C}_{\mc{N}}  & \di\frac{V^{\C}_{\mc{N}}}{V^{\C}_{b}} & \delta^{\C}_{\mc{N}}
  & V^{\R}_{\mc{N}}  & \di\frac{V^{\R}_{\mc{N}}}{V^{\R}_{b}} & \delta^{\R}_{\mc{N}} \\ 
\hline \hline
\endhead
\di \AMiiEiM 
  &{\AMiiEiG}
  &\di\AMiiEiCnV   &\di\AMiiEiCnVpBall  &\di\AMiiEiCdf   
  &\di\AMiiEiRnV   &\di\AMiiEiRnVpBall  &\di\AMiiEiRdf \\ \hline
\di \AMiiEiiM 
  &{\AMiiEiiG}
  &\di\AMiiEiiCnV   &\di\AMiiEiiCnVpBall  &\di\AMiiEiiCdf   
  &\di\AMiiEiiRnV   &\di\AMiiEiiRnVpBall  &\di\AMiiEiiRdf \\ \hline
\end{longtable}

\medskip

\noindent
$3\times 3$ matrices:

\begin{longtable}[H]{    | >{$}w{c}{20mm}<{$} | >{$}w{c}{20mm}<{$} |
       >{$}w{c}{5mm}<{$} | >{$}w{c}{5mm}<{$}  | >{$}w{c}{5mm}<{$}  |
       >{$}w{c}{5mm}<{$} | >{$}w{c}{5mm}<{$}  | >{$}w{c}{10mm}<{$} |}
\hline
\text{Matrix} & \text{Graph} 
  & V^{\C}_{\mc{N}}  & \di\frac{V^{\C}_{\mc{N}}}{V^{\C}_{b}} & \delta^{\C}_{\mc{N}}
  & V^{\R}_{\mc{N}}  & \di\frac{V^{\R}_{\mc{N}}}{V^{\R}_{b}} & \delta^{\R}_{\mc{N}} \\ 
\hline \hline
\endhead
\di \AMiiiEiM 
  &\AMiiiEiG
  &\di\AMiiiEiCnV   &\di\AMiiiEiCnVpBall  &\di\AMiiiEiCdf   
  &\di\AMiiiEiRnV   &\di\AMiiiEiRnVpBall  &\di\AMiiiEiRdf \\ \hline
\di \AMiiiEiiM 
  &\AMiiiEiiG
  &\di\AMiiiEiiCnV   &\di\AMiiiEiiCnVpBall  &\di\AMiiiEiiCdf   
  &\di\AMiiiEiiRnV   &\di\AMiiiEiiRnVpBall  &\di\AMiiiEiiRdf \\ \hline
\di \AMiiiEiiiM 
  &\AMiiiEiiiG
  &\di\AMiiiEiiiCnV   &\di\AMiiiEiiiCnVpBall  &\di\AMiiiEiiiCdf   
  &\di\AMiiiEiiiRnV   &\di\AMiiiEiiiRnVpBall  &\di\AMiiiEiiiRdf \\ \hline
\di \AMiiiEivM 
  &\AMiiiEivG
  &\di\AMiiiEivCnV   &\di\AMiiiEivCnVpBall  &\di\AMiiiEivCdf   
  &\di\AMiiiEivRnV   &\di\AMiiiEivRnVpBall  &\di\AMiiiEivRdf \\ \hline
\end{longtable}

\medskip

\noindent
$4\times 4$ matrices:

\noindent
\begin{longtable}[H]{    | >{$}w{c}{20mm}<{$} | >{$}w{c}{20mm}<{$} |
       >{$}w{c}{5mm}<{$} | >{$}w{c}{5mm}<{$}  | >{$}w{c}{5mm}<{$}  |
       >{$}w{c}{5mm}<{$} | >{$}w{c}{5mm}<{$}  | >{$}w{c}{10mm}<{$} |}
\hline
\text{Matrix} & \text{Graph} 
  & V^{\C}_{\mc{N}}  & \di\frac{V^{\C}_{\mc{N}}}{V^{\C}_{b}} & \delta^{\C}_{\mc{N}}
  & V^{\R}_{\mc{N}}  & \di\frac{V^{\R}_{\mc{N}}}{V^{\R}_{b}} & \delta^{\R}_{\mc{N}} \\ 
\hline \hline
\endhead
\di \AMivEiM 
  &\AMivEiG
  &\di\AMivEiCnV     &\di\AMivEiCnVpBall    &\di\AMivEiCdf   
  &\di\AMivEiRnV     &\di\AMivEiRnVpBall    &\di\AMivEiRdf   \\ \hline
\di \AMivEiiM 
  &\AMivEiiG
  &\di\AMivEiiCnV    &\di\AMivEiiCnVpBall    &\di\AMivEiiCdf  
  &\di\AMivEiiRnV    &\di\AMivEiiRnVpBall    &\di\AMivEiiRdf \\ \hline
\di \AMivEiiiM 
  &\AMivEiiiG
  &\di\AMivEiiiCnV   &\di\AMivEiiiCnVpBall   &\di\AMivEiiiCdf
  &\di\AMivEiiiRnV   &\di\AMivEiiiRnVpBall   &\di\AMivEiiiRdf \\ \hline
\di \AMivEivM 
  &\AMivEivG
  &\di\AMivEivCnV    &\di\AMivEivCnVpBall    &\di\AMivEivCdf  
  &\di\AMivEivRnV    &\di\AMivEivRnVpBall    &\di\AMivEivRdf  \\ \hline
\di \AMivEvM 
  &\AMivEvG
  &\di\AMivEvCnV     &\di\AMivEvCnVpBall     &\di\AMivEvCdf   
  &\di\AMivEvRnV     &\di\AMivEvRnVpBall     &\di\AMivEvRdf   \\ \hline
\di \AMivEviM 
  &\AMivEviG
  &\di\AMivEviCnV    &\di\AMivEviCnVpBall    &\di\AMivEviCdf  
  &\di\AMivEviRnV    &\di\AMivEviRnVpBall    &\di\AMivEviRdf  \\ \hline
\di \AMivEviiM 
  &\AMivEviiG
  &\di\AMivEviiCnV   &\di\AMivEviiCnVpBall   &\di\AMivEviiCdf 
  &\di\AMivEviiRnV   &\di\AMivEviiRnVpBall   &\di\AMivEviiRdf \\ \hline
\di \AMivEviiiM 
  &\AMivEviiiG
  &\di\AMivEviiiCnV  &\di\AMivEviiiCnVpBall  &\di\AMivEviiiCdf 
  &\di\AMivEviiiRnV  &\di\AMivEviiiRnVpBall  &\di\AMivEviiiRdf \\ \hline
\di \AMivEixM 
  &\AMivEixG
  &\di\AMivEixCnV    &\di\AMivEixCnVpBall    &\di\AMivEixCdf  
  &\di\AMivEixRnV    &\di\AMivEixRnVpBall    &\di\AMivEixRdf  \\ \hline
\di \AMivExM 
  &\AMivExG
  &\di\AMivExCnV     &\di\AMivExCnVpBall     &\di\AMivExCdf   
  &\di\AMivExRnV     &\di\AMivExRnVpBall     &\di\AMivExRdf   \\ \hline
\di \AMivExiM 
  &\AMivExiG
  &\di\AMivExiCnV    &\di\AMivExiCnVpBall    &\di\AMivExiCdf   
  &\di\AMivExiRnV    &\di\AMivExiRnVpBall    &\di\AMivExiRdf   \\ \hline
\end{longtable}

\medskip

\noindent
$5\times 5$ matrices:

\noindent
\begin{longtable}[H]{    | >{$}w{c}{20mm}<{$} | >{$}w{c}{20mm}<{$} |
       >{$}w{c}{5mm}<{$} | >{$}w{c}{5mm}<{$}  | >{$}w{c}{5mm}<{$}  |
       >{$}w{c}{5mm}<{$} | >{$}w{c}{5mm}<{$}  | >{$}w{c}{10mm}<{$} |}
\hline
\text{Matrix} & \text{Graph} 
  & V^{\C}_{\mc{N}}  & \di\frac{V^{\C}_{\mc{N}}}{V^{\C}_{b}} & \delta^{\C}_{\mc{N}}
  & V^{\R}_{\mc{N}}  & \di\frac{V^{\R}_{\mc{N}}}{V^{\R}_{b}} & \delta^{\R}_{\mc{N}} \\ 
\hline \hline
\endhead
\di \AMvEiM 
  &\AMvEiG
  &\di\AMvEiCnV    &\di\AMvEiCnVpBall    &\di{\scriptstyle\AMvEiCdf}  
  &\di\AMvEiRnV    &\di\AMvEiRnVpBall    &\di\AMvEiRdf  \\ \hline
\di \AMvEiiM 
  &\AMvEiiG
  &\di\AMvEiiCnV    &\di\AMvEiiCnVpBall    &\di{\scriptstyle\AMvEiiCdf}  
  &\di\AMvEiiRnV    &\di\AMvEiiRnVpBall    &\di\AMvEiiRdf  \\ \hline
\di \AMvEiiiM 
  &\AMvEiiiG
  &\di\AMvEiiiCnV    &\di\AMvEiiiCnVpBall    &\di{\scriptstyle\AMvEiiiCdf}  
  &\di\AMvEiiiRnV    &\di\AMvEiiiRnVpBall    &\di\AMvEiiiRdf  \\ \hline
\di \AMvEivM
  &\AMvEivG
  &\di\AMvEivCnV    &\di\AMvEivCnVpBall    &\di{\scriptstyle\AMvEivCdf}  
  &\di\AMvEivRnV    &\di\AMvEivRnVpBall    &\di\AMvEivRdf  \\ \hline
\di \AMvEvM 
  &\AMvEvG
  &\di\AMvEvCnV    &\di\AMvEvCnVpBall    &\di\AMvEvCdf  
  &\di\AMvEvRnV    &\di\AMvEvRnVpBall    &\di\AMvEvRdf  \\ \hline
\di \AMvEviM 
  &\AMvEviG
  &\di\AMvEviCnV    &\di\AMvEviCnVpBall    &\di\AMvEviCdf  
  &\di\AMvEviRnV    &\di\AMvEviRnVpBall    &\di\AMvEviRdf  \\ \hline
\di \AMvEviiM 
  &\AMvEviiG
  &\di\AMvEviiCnV    &\di\AMvEviiCnVpBall    &\di\AMvEviiCdf  
  &\di\AMvEviiRnV    &\di\AMvEviiRnVpBall    &\di\AMvEviiRdf  \\ \hline
\di \AMvEviiiM 
  &\AMvEviiiG
  &\di\AMvEviiiCnV    &\di\AMvEviiiCnVpBall    &\di\AMvEviiiCdf  
  &\di\AMvEviiiRnV    &\di\AMvEviiiRnVpBall    &\di\AMvEviiiRdf  \\ \hline
\di \AMvEixM 
  &\AMvEixG
  &\di\AMvEixCnV    &\di\AMvEixCnVpBall    &\di\AMvEixCdf  
  &\di\AMvEixRnV    &\di\AMvEixRnVpBall    &\di\AMvEixRdf  \\ \hline
\di \AMvExM 
  &\AMvExG
  &\di\AMvExCnV    &\di\AMvExCnVpBall    &\di\AMvExCdf  
  &\di\AMvExRnV    &\di\AMvExRnVpBall    &\di\AMvExRdf  \\ \hline
\di \AMvExiM 
  &\AMvExiG
  &\di\AMvExiCnV    &\di\AMvExiCnVpBall    &\di\AMvExiCdf  
  &\di\AMvExiRnV    &\di\AMvExiRnVpBall    &\di\AMvExiRdf  \\ \hline
\di \AMvExiiM 
  &\AMvExiiG
  &\di\AMvExiiCnV    &\di\AMvExiiCnVpBall    &\di\AMvExiiCdf  
  &\di\AMvExiiRnV    &\di\AMvExiiRnVpBall    &\di\AMvExiiRdf  \\ \hline
\di \AMvExiiiM 
  &\AMvExiiiG
  &\di\AMvExiiiCnV    &\di\AMvExiiiCnVpBall    &\di\AMvExiiiCdf  
  &\di\AMvExiiiRnV    &\di\AMvExiiiRnVpBall    &\di\AMvExiiiRdf  \\ \hline
\di \AMvExivM
  &\AMvExivG
  &\di\AMvExivCnV    &\di\AMvExivCnVpBall    &\di\AMvExivCdf  
  &\di\AMvExivRnV    &\di\AMvExivRnVpBall    &\di\AMvExivRdf  \\ \hline
\di \AMvExvM 
  &\AMvExvG
  &\di\AMvExvCnV    &\di\AMvExvCnVpBall    &\di\AMvExvCdf  
  &\di\AMvExvRnV    &\di\AMvExvRnVpBall    &\di\AMvExvRdf  \\ \hline
\di \AMvExviM 
  &\AMvExviG
  &\di\AMvExviCnV    &\di\AMvExviCnVpBall    &\di\AMvExviCdf  
  &\di\AMvExviRnV    &\di\AMvExviRnVpBall    &\di\AMvExviRdf  \\ \hline
\di \AMvExviiM 
  &\AMvExviiG
  &\di\AMvExviiCnV    &\di\AMvExviiCnVpBall    &\di\AMvExviiCdf  
  &\di\AMvExviiRnV    &\di\AMvExviiRnVpBall    &\di\AMvExviiRdf  \\ \hline
\di \AMvExviiiM 
  &\AMvExviiiG
  &\di\AMvExviiiCnV    &\di\AMvExviiiCnVpBall    &\di\AMvExviiiCdf  
  &\di\AMvExviiiRnV    &\di\AMvExviiiRnVpBall    &\di\AMvExviiiRdf  \\ \hline
\di \AMvExixM 
  &\AMvExixG
  &\di\AMvExixCnV    &\di\AMvExixCnVpBall    &\di\AMvExixCdf  
  &\di\AMvExixRnV    &\di\AMvExixRnVpBall    &\di\AMvExixRdf  \\ \hline
\di \AMvExxM 
  &\AMvExxG
  &\di\AMvExxCnV    &\di\AMvExxCnVpBall    &\di\AMvExxCdf  
  &\di\AMvExxRnV    &\di\AMvExxRnVpBall    &\di\AMvExxRdf  \\ \hline
\di \AMvExxiM 
  &\AMvExxiG
  &\di\AMvExxiCnV    &\di\AMvExxiCnVpBall    &\di\AMvExxiCdf  
  &\di\AMvExxiRnV    &\di\AMvExxiRnVpBall    &\di\AMvExxiRdf  \\ \hline
\di \AMvExxiiM 
  &\AMvExxiiG
  &\di\AMvExxiiCnV    &\di\AMvExxiiCnVpBall    &\di\AMvExxiiCdf  
  &\di\AMvExxiiRnV    &\di\AMvExxiiRnVpBall    &\di\AMvExxiiRdf  \\ \hline
\di \AMvExxiiiM 
  &\AMvExxiiiG
  &\di\AMvExxiiiCnV    &\di\AMvExxiiiCnVpBall    &\di\AMvExxiiiCdf  
  &\di\AMvExxiiiRnV    &\di\AMvExxiiiRnVpBall    &\di\AMvExxiiiRdf  \\ \hline
\di \AMvExxivM
  &\AMvExxivG
  &\di\AMvExxivCnV    &\di\AMvExxivCnVpBall    &\di\AMvExxivCdf  
  &\di\AMvExxivRnV    &\di\AMvExxivRnVpBall    &\di\AMvExxivRdf  \\ \hline
\di \AMvExxvM 
  &\AMvExxvG
  &\di\AMvExxvCnV    &\di\AMvExxvCnVpBall    &\di\AMvExxvCdf  
  &\di\AMvExxvRnV    &\di\AMvExxvRnVpBall    &\di\AMvExxvRdf  \\ \hline
\di \AMvExxviM 
  &\AMvExxviG
  &\di\AMvExxviCnV    &\di\AMvExxviCnVpBall    &\di\AMvExxviCdf  
  &\di\AMvExxviRnV    &\di\AMvExxviRnVpBall    &\di\AMvExxviRdf  \\ \hline
\di \AMvExxviiM 
  &\AMvExxviiG
  &\di\AMvExxviiCnV    &\di\AMvExxviiCnVpBall    &\di\AMvExxviiCdf  
  &\di\AMvExxviiRnV    &\di\AMvExxviiRnVpBall    &\di\AMvExxviiRdf  \\ \hline
\di \AMvExxviiiM 
  &\AMvExxviiiG
  &\di\AMvExxviiiCnV    &\di\AMvExxviiiCnVpBall    &\di\AMvExxviiiCdf  
  &\di\AMvExxviiiRnV    &\di\AMvExxviiiRnVpBall    &\di\AMvExxviiiRdf  \\ \hline
\di \AMvExxixM 
  &\AMvExxixG
  &\di\AMvExxixCnV    &\di\AMvExxixCnVpBall    &\di\AMvExxixCdf  
  &\di\AMvExxixRnV    &\di\AMvExxixRnVpBall    &\di\AMvExxixRdf  \\ \hline
\di \AMvExxxM 
  &\AMvExxxG
  &\di\AMvExxxCnV    &\di\AMvExxxCnVpBall    &\di\AMvExxxCdf  
  &\di\AMvExxxRnV    &\di\AMvExxxRnVpBall    &\di\AMvExxxRdf  \\ \hline
\di \AMvExxxiM 
  &\AMvExxxiG
  &\di\AMvExxxiCnV    &\di\AMvExxxiCnVpBall    &\di\AMvExxxiCdf  
  &\di\AMvExxxiRnV    &\di\AMvExxxiRnVpBall    &\di\AMvExxxiRdf  \\ \hline
\di \AMvExxxiiM 
  &\AMvExxxiiG
  &\di\AMvExxxiiCnV    &\di\AMvExxxiiCnVpBall    &\di\AMvExxxiiCdf  
  &\di\AMvExxxiiRnV    &\di\AMvExxxiiRnVpBall    &\di\AMvExxxiiRdf  \\ \hline
\di \AMvExxxiiiM 
  &\AMvExxxiiiG
  &\di\AMvExxxiiiCnV    &\di\AMvExxxiiiCnVpBall    &\di\AMvExxxiiiCdf  
  &\di\AMvExxxiiiRnV    &\di\AMvExxxiiiRnVpBall    &\di\AMvExxxiiiRdf  \\ \hline
\di \AMvExxxivM 
  &\AMvExxxivG
  &\di\AMvExxxivCnV    &\di\AMvExxxivCnVpBall    &\di\AMvExxxivCdf  
  &\di\AMvExxxivRnV    &\di\AMvExxxivRnVpBall    &\di\AMvExxxivRdf  \\ \hline
\end{longtable}

\bibliographystyle{plain}

\bibliography{reducedvolume}

\end{document}